\documentclass[10pt,journal,compsoc]{IEEEtran}
\usepackage{amsmath,amssymb,booktabs,graphicx,xcolor,url,array}
\newcommand{\PsevenCTJoneHi}{0.995}
\newcommand{\PsevenCTJoneLo}{0.990}
\newcommand{\PsevenCTJtwoHi}{0.998}
\newcommand{\PsevenCTJtwoLo}{0.987}
\newcommand{\PsevenCTNaiveShortHi}{13}
\newcommand{\PsevenCTNaiveShortLo}{5}
\newcommand{\PsevenCTUnifOverHi}{51}
\newcommand{\PsevenCTUnifOverLo}{19}
\newcommand{\PsevenCalMissFourEightLaw}{173}
\newcommand{\PsevenCalMissFourEightMeas}{87}
\newcommand{\PsevenCalMissRnOTELaw}{38}
\newcommand{\PsevenCalMissRnOTEMeas}{163}
\newcommand{\PsevenCalibC}{3.85}
\newcommand{\PsevenClientEngineMax}{3.02}
\newcommand{\PsevenContEight}{1.602}
\newcommand{\PsevenDecExHi}{1.009}
\newcommand{\PsevenDecExLo}{0.966}
\newcommand{\PsevenDecN}{9}
\newcommand{\PsevenDocCvLo}{0.50}
\newcommand{\PsevenDocNaiveHi}{1.00}
\newcommand{\PsevenDocShareCiHalf}{0.01}
\newcommand{\PsevenDocShareOneTwoEight}{0.87}
\newcommand{\PsevenDocShareSixtyFour}{0.79}
\newcommand{\PsevenDocShareTwoFiveSix}{0.96}
\newcommand{\PsevenDocShufLbHi}{1.80}
\newcommand{\PsevenDocShufLbLo}{1.79}
\newcommand{\PsevenDocs}{256}
\newcommand{\PsevenE}{128}
\newcommand{\PsevenEeDecCells}{45}
\newcommand{\PsevenEeGOneOMb}{\textbf{8}}
\newcommand{\PsevenEeGOneOWc}{\textbf{7}}
\newcommand{\PsevenEeGOneOWt}{\textbf{6}}
\newcommand{\PsevenEeGOneQMb}{9}
\newcommand{\PsevenEeGOneQWc}{\textbf{7}}
\newcommand{\PsevenEeGoneBadBtt}{seven}
\newcommand{\PsevenEeGoneBadN}{eight}
\newcommand{\PsevenEeGoneBadOMb}{1.001}
\newcommand{\PsevenEeGoneBadOWc}{1.032, 1.101}
\newcommand{\PsevenEeGoneBadOWt}{0.842, 0.897, 1.004}

\newcommand{\PsevenEeGoneBadQWc}{0.867, 0.886}
\newcommand{\PsevenEeGoneRefPairs}{four}
\newcommand{\PsevenEeHeldGOne}{1/5}
\newcommand{\PsevenEeHeldOOne}{5/5}
\newcommand{\PsevenEeHeldOThree}{5/5}
\newcommand{\PsevenEeHeldOTwo}{5/5}
\newcommand{\PsevenEeHeldPOne}{3/5}
\newcommand{\PsevenEeHeldRThree}{3/5}
\newcommand{\PsevenEeHeldRTwo}{5/5}
\newcommand{\PsevenEeHeldSOne}{4/5}
\newcommand{\PsevenEeHeldWOne}{5/5}
\newcommand{\PsevenEeHeldWTwo}{2/5}
\newcommand{\PsevenEeOOneOMb}{15}
\newcommand{\PsevenEeOOneOWc}{15}
\newcommand{\PsevenEeOOneOWt}{15}
\newcommand{\PsevenEeOOneQMb}{15}
\newcommand{\PsevenEeOOneQWc}{15}
\newcommand{\PsevenEeOThreeOMb}{9}
\newcommand{\PsevenEeOThreeOWc}{9}
\newcommand{\PsevenEeOThreeOWt}{9}
\newcommand{\PsevenEeOThreeQMb}{9}
\newcommand{\PsevenEeOThreeQWc}{9}
\newcommand{\PsevenEeOTwoOMb}{9}
\newcommand{\PsevenEeOTwoOWc}{9}
\newcommand{\PsevenEeOTwoOWt}{9}
\newcommand{\PsevenEeOTwoQMb}{9}
\newcommand{\PsevenEeOTwoQWc}{9}
\newcommand{\PsevenEeOccCells}{75}
\newcommand{\PsevenEePOneOMb}{\textbf{0}}
\newcommand{\PsevenEePOneOWc}{6}
\newcommand{\PsevenEePOneOWt}{6}
\newcommand{\PsevenEePOneQMb}{\textbf{3}}
\newcommand{\PsevenEePOneQWc}{6}
\newcommand{\PsevenEePoneBadHiOMb}{1.10}
\newcommand{\PsevenEePoneBadHiQMb}{1.25}
\newcommand{\PsevenEePoneBadLoOMb}{1.04}
\newcommand{\PsevenEePoneBadLoQMb}{1.20}
\newcommand{\PsevenEePoneBadWordQMb}{three}
\newcommand{\PsevenEePoneCellsOMb}{6}
\newcommand{\PsevenEePoneCellsQMb}{6}
\newcommand{\PsevenEePoneInOMb}{0}
\newcommand{\PsevenEePoneInQMb}{3}
\newcommand{\PsevenEeRthreeBadNOMb}{32}
\newcommand{\PsevenEeRthreeBadNQMb}{64}
\newcommand{\PsevenEeRthreeBadOMb}{1.28}
\newcommand{\PsevenEeRthreeBadQMb}{1.43}
\newcommand{\PsevenEeRthreeOMb}{\textbf{1.28}}
\newcommand{\PsevenEeRthreeOWc}{2.40}
\newcommand{\PsevenEeRthreeOWt}{2.09}
\newcommand{\PsevenEeRthreeQMb}{\textbf{1.43}}
\newcommand{\PsevenEeRthreeQWc}{1.86}
\newcommand{\PsevenEeRtwoMin}{1.055}
\newcommand{\PsevenEeRtwoOMb}{1.06}
\newcommand{\PsevenEeRtwoOWc}{1.22}
\newcommand{\PsevenEeRtwoOWt}{1.07}
\newcommand{\PsevenEeRtwoQMb}{1.11}
\newcommand{\PsevenEeRtwoQWc}{1.14}

\newcommand{\PsevenEeRulesRefutedCap}{Five}
\newcommand{\PsevenEeSoneBadOWc}{+0.014}
\newcommand{\PsevenEeSoneOMb}{\ensuremath{-}0.24}
\newcommand{\PsevenEeSoneOWc}{\textbf{+0.01}}
\newcommand{\PsevenEeSoneOWt}{\ensuremath{-}0.02}
\newcommand{\PsevenEeSoneQMb}{\ensuremath{-}0.09}
\newcommand{\PsevenEeSoneQWc}{\ensuremath{-}0.02}
\newcommand{\PsevenEeWoneOMb}{1.78}
\newcommand{\PsevenEeWoneOWc}{2.54}
\newcommand{\PsevenEeWoneOWt}{2.30}
\newcommand{\PsevenEeWoneQMb}{1.72}
\newcommand{\PsevenEeWoneQWc}{2.48}
\newcommand{\PsevenEeWtwoBadOMb}{0.375}
\newcommand{\PsevenEeWtwoBadQMb}{0.404}
\newcommand{\PsevenEeWtwoBadQWc}{0.686}
\newcommand{\PsevenEeWtwoOMb}{\textbf{0.37}}
\newcommand{\PsevenEeWtwoOWc}{0.89}
\newcommand{\PsevenEeWtwoOWt}{0.73}
\newcommand{\PsevenEeWtwoQMb}{\textbf{0.40}}
\newcommand{\PsevenEeWtwoQWc}{\textbf{0.69}}
\newcommand{\PsevenEoneGaussCells}{6}
\newcommand{\PsevenEoneGaussOff}{0}
\newcommand{\PsevenEoneRows}{4 & 32 & 1.276 & 1.300 & 1.302 & 1.417 \\ 4 & 128 & 1.276 & 1.281 & 1.282 & 1.378 \\ 4 & 512 & 1.276 & 1.275 & 1.278 & 1.358 \\ 8 & 32 & 1.602 & 1.641 & 1.640 & 1.896 \\ 8 & 128 & 1.602 & 1.614 & 1.608 & 1.829 \\ 8 & 512 & 1.602 & 1.608 & 1.605 & 1.775 \\ 16 & 32 & 2.004 & 2.135 & 2.107 & 2.672 \\ 16 & 128 & 2.004 & 2.065 & 2.029 & 2.514 \\ 16 & 512 & 2.004 & 2.041 & 2.013 & 2.408 \\}

\newcommand{\PsevenEtBmOTE}{1.6}
\newcommand{\PsevenEtBmPredKBOTE}{6.0}
\newcommand{\PsevenEtBmPredSOTE}{1.2}
\newcommand{\PsevenEtBmPredSTT}{1.5}
\newcommand{\PsevenEtBmTT}{100}
\newcommand{\PsevenEtGEight}{\ensuremath{-}21}
\newcommand{\PsevenEtGEightHi}{11}
\newcommand{\PsevenEtGEightLo}{\ensuremath{-}53}
\newcommand{\PsevenEtGOneTwoEight}{132}
\newcommand{\PsevenEtGOneTwoEightHi}{206}
\newcommand{\PsevenEtGOneTwoEightLo}{58}
\newcommand{\PsevenEtGTwo}{94}
\newcommand{\PsevenEtGTwoHi}{125}
\newcommand{\PsevenEtGTwoLo}{64}
\newcommand{\PsevenEtGpuH}{11.1}
\newcommand{\PsevenEtGsegTT}{\ensuremath{-}24}
\newcommand{\PsevenEtKB}{1}
\newcommand{\PsevenEtPhaseFwd}{21--23}

\newcommand{\PsevenEtQ}{2}
\newcommand{\PsevenEtRnEight}{+49}
\newcommand{\PsevenEtRnEightHi}{126}
\newcommand{\PsevenEtRnEightLo}{\ensuremath{-}28}
\newcommand{\PsevenEtRnOneTwoEight}{+104}
\newcommand{\PsevenEtRnOneTwoEightHi}{178}
\newcommand{\PsevenEtRnOneTwoEightLo}{29}
\newcommand{\PsevenEtRnPredEight}{\ensuremath{-}11}
\newcommand{\PsevenEtRnPredOneTwoEight}{+324}
\newcommand{\PsevenEtRnPredTwo}{\ensuremath{-}12}
\newcommand{\PsevenEtRnTwo}{\ensuremath{-}6}
\newcommand{\PsevenEtRnTwoHi}{60}
\newcommand{\PsevenEtRnTwoLo}{\ensuremath{-}72}
\newcommand{\PsevenEtS}{1}
\newcommand{\PsevenEtShiftHi}{535}
\newcommand{\PsevenEtShiftLo}{\ensuremath{-}88}
\newcommand{\PsevenEtShiftOTE}{\ensuremath{-}12}

\newcommand{\PsevenEtShiftTTpct}{2.9}
\newcommand{\PsevenEtSn}{3}
\newcommand{\PsevenEtVHi}{88}
\newcommand{\PsevenEtVLo}{83}
\newcommand{\PsevenEtVfiveCells}{5}
\newcommand{\PsevenEtVfiveEmpty}{4}
\newcommand{\PsevenEtVfiveRows}{192}
\newcommand{\PsevenEtVfiveRsq}{0.09}
\newcommand{\PsevenEtVfiveSlope}{\ensuremath{-}97}
\newcommand{\PsevenEtVonenS}{4}

\newcommand{\PsevenEtWithinFourMax}{0.23}
\newcommand{\PsevenExpEightOneTwoEight}{2.8}
\newcommand{\PsevenExpEightTwo}{1.8}
\newcommand{\PsevenExpFourOneTwoEight}{5.3}
\newcommand{\PsevenExpFourTwo}{2.2}

\newcommand{\PsevenFluidCalSixteen}{2.037}

\newcommand{\PsevenFluidTestSixteen}{2.004}
\newcommand{\PsevenGainRows}{4, eplb-0 & 2 & $+14.3$ & 1.37$\to$1.24 & $+55$ & $+82$ \\  & 8 & $+44.9$ & 1.29$\to$1.14 & $+173$ & $+87$ \\  & 32 & $+61.2$ & 1.27$\to$1.10 & $+236$ & $+221$ \\  & 128 & $+57.6$ & 1.26$\to$1.08 & $+222$ & $+348$ \\ \addlinespace[2pt] 4, eplb-N & 2 & $-13.0$ & 1.37$\to$1.26 & $-50$ & $-19$ \\  & 8 & $-0.3$ & 1.29$\to$1.13 & $-1$ & $-16$ \\  & 32 & $+16.4$ & 1.27$\to$1.09 & $+63$ & $+32$ \\  & 128 & $+10.0$ & 1.26$\to$1.08 & $+38$ & $+163$ \\ \addlinespace[2pt] 8, eplb-0 & 2 & $+25.4$ & 1.66$\to$1.37 & $+98$ & $-75$ \\  & 8 & $+37.7$ & 1.61$\to$1.22 & $+145$ & $+152$ \\  & 32 & $+29.6$ & 1.59$\to$1.17 & $+114$ & $+509$ \\  & 128 & $+18.8$ & 1.58$\to$1.15 & $+78$ & $+497$ \\}
\newcommand{\PsevenGaussHi}{1.00}
\newcommand{\PsevenGaussLo}{0.92}
\newcommand{\PsevenGpuDriftFullMax}{0.27}
\newcommand{\PsevenGpuDriftMax}{0.13}
\newcommand{\PsevenGpuFrozenHone}{NO DATA}
\newcommand{\PsevenGpuHone}{supported}
\newcommand{\PsevenGpuHtwo}{refuted}
\newcommand{\PsevenGpuRows}{2 & 6.54 & 6.46 & 6.56 & 9.94 & 10.01 \\ 8 & 7.85 & 7.76 & 7.86 & 13.24 & 13.09 \\ 32 & 9.39 & 9.17 & 9.36 & 18.05 & 17.54 \\ 128 & 12.39 & 12.04 & 12.23 & 26.17 & 25.68 \\ 256 & 18.21 & 18.42 & 18.66 & 32.01 & 31.70 \\}
\newcommand{\PsevenGuardHoneExt}{resolution limited}
\newcommand{\PsevenGuardHtwoExt}{mixed}
\newcommand{\PsevenGuardHtwoExtInside}{2}
\newcommand{\PsevenGuardRelSigEightEight}{0.68}
\newcommand{\PsevenGuardRelSigEightTwo}{0.77}

\newcommand{\PsevenHOneEightEight}{+152}
\newcommand{\PsevenHOneEightEightHi}{180}
\newcommand{\PsevenHOneEightEightLo}{123}
\newcommand{\PsevenHOneEightTwo}{-75}
\newcommand{\PsevenHOneEightTwoHi}{-41}
\newcommand{\PsevenHOneEightTwoLo}{-110}
\newcommand{\PsevenHOneFourEight}{+87}
\newcommand{\PsevenHOneFourEightHi}{101}
\newcommand{\PsevenHOneFourEightLo}{74}
\newcommand{\PsevenHOneFourTwo}{+82}
\newcommand{\PsevenHOneFourTwoHi}{98}
\newcommand{\PsevenHOneFourTwoLo}{66}
\newcommand{\PsevenHoneSigmaMax}{0.30}
\newcommand{\PsevenHtwoC}{3.85}
\newcommand{\PsevenHtwoForm}{Q}

\newcommand{\PsevenHtwoMeasOneTwoEight}{497}
\newcommand{\PsevenHtwoMeasThirtyTwo}{509}

\newcommand{\PsevenHtwoMissHi}{6.4}
\newcommand{\PsevenHtwoMissLo}{4.5}
\newcommand{\PsevenHtwoNcal}{9}
\newcommand{\PsevenHtwoNpred}{4}

\newcommand{\PsevenHtwoPredOneTwoEight}{78}
\newcommand{\PsevenHtwoPredThirtyTwo}{114}

\newcommand{\PsevenHtwoRzForm}{A}
\newcommand{\PsevenHtwoRzTs}{96}
\newcommand{\PsevenHtwoRzVerdict}{mixed}
\newcommand{\PsevenHtwoRzWithin}{2}
\newcommand{\PsevenHtwoTs}{512}

\newcommand{\PsevenHtwoTsGridHi}{512}
\newcommand{\PsevenHtwoTsGridLo}{32}
\newcommand{\PsevenHtwoTsPriorHi}{512}
\newcommand{\PsevenHtwoTsPriorLo}{64}
\newcommand{\PsevenHtwoTsSimA}{96}
\newcommand{\PsevenHtwoTsSimB}{192}
\newcommand{\PsevenHtwoWithin}{1}
\newcommand{\PsevenInFlightEightOneTwoEight}{1{,}024}
\newcommand{\PsevenInFlightEightTwo}{16}
\newcommand{\PsevenInFlightFourOneTwoEight}{512}
\newcommand{\PsevenInFlightFourTwo}{8}
\newcommand{\PsevenK}{8}
\newcommand{\PsevenL}{48}

\newcommand{\PsevenLbMcTestSixtyFour}{1.178}

\newcommand{\PsevenLbNfCalSixtyFour}{1.299}

\newcommand{\PsevenLbNfTestSixteen}{1.076}

\newcommand{\PsevenLbNfTestThirtyTwo}{1.137}

\newcommand{\PsevenLbRsCalSixtyFour}{1.102}

\newcommand{\PsevenLbRsTestSixteen}{1.079}

\newcommand{\PsevenLbRsTestThirtyTwo}{1.131}

\newcommand{\PsevenLbZrTestEight}{1.044}

\newcommand{\PsevenLedAllDec}{78}
\newcommand{\PsevenLedAllH}{53}
\newcommand{\PsevenLedAllM}{4}
\newcommand{\PsevenLedAllN}{7}
\newcommand{\PsevenLedAllO}{13}
\newcommand{\PsevenLedAllR}{21}
\newcommand{\PsevenLedCTelevenH}{4}
\newcommand{\PsevenLedCTelevenM}{0}
\newcommand{\PsevenLedCTelevenN}{1}
\newcommand{\PsevenLedCTelevenO}{0}
\newcommand{\PsevenLedCTelevenR}{0}
\newcommand{\PsevenLedCTtwelveH}{1}
\newcommand{\PsevenLedCTtwelveM}{1}
\newcommand{\PsevenLedCTtwelveN}{0}
\newcommand{\PsevenLedCTtwelveO}{0}
\newcommand{\PsevenLedCTtwelveR}{0}
\newcommand{\PsevenLedCpuH}{2}
\newcommand{\PsevenLedCpuM}{2}
\newcommand{\PsevenLedCpuN}{0}
\newcommand{\PsevenLedCpuO}{0}
\newcommand{\PsevenLedCpuR}{3}
\newcommand{\PsevenLedEeightH}{38}
\newcommand{\PsevenLedEeightM}{0}
\newcommand{\PsevenLedEeightN}{0}
\newcommand{\PsevenLedEeightO}{0}
\newcommand{\PsevenLedEeightR}{12}
\newcommand{\PsevenLedEfiveH}{0}
\newcommand{\PsevenLedEfiveM}{0}
\newcommand{\PsevenLedEfiveN}{0}
\newcommand{\PsevenLedEfiveO}{3}
\newcommand{\PsevenLedEfiveR}{0}
\newcommand{\PsevenLedEfourH}{0}
\newcommand{\PsevenLedEfourM}{0}
\newcommand{\PsevenLedEfourN}{0}
\newcommand{\PsevenLedEfourO}{3}
\newcommand{\PsevenLedEfourR}{0}
\newcommand{\PsevenLedEoneH}{2}
\newcommand{\PsevenLedEoneM}{0}
\newcommand{\PsevenLedEoneN}{0}
\newcommand{\PsevenLedEoneO}{0}
\newcommand{\PsevenLedEoneR}{3}
\newcommand{\PsevenLedEsevenH}{0}
\newcommand{\PsevenLedEsevenM}{0}
\newcommand{\PsevenLedEsevenN}{0}
\newcommand{\PsevenLedEsevenO}{3}
\newcommand{\PsevenLedEsevenR}{0}
\newcommand{\PsevenLedEsixH}{0}
\newcommand{\PsevenLedEsixM}{0}
\newcommand{\PsevenLedEsixN}{0}
\newcommand{\PsevenLedEsixO}{4}
\newcommand{\PsevenLedEsixR}{0}
\newcommand{\PsevenLedEthreeH}{3}
\newcommand{\PsevenLedEthreeM}{1}
\newcommand{\PsevenLedEthreeN}{4}
\newcommand{\PsevenLedEthreeO}{0}
\newcommand{\PsevenLedEthreeR}{0}
\newcommand{\PsevenLedEtwelveH}{0}
\newcommand{\PsevenLedEtwelveM}{0}
\newcommand{\PsevenLedEtwelveN}{2}
\newcommand{\PsevenLedEtwelveO}{0}
\newcommand{\PsevenLedEtwelveR}{0}
\newcommand{\PsevenLedFrozDec}{60}
\newcommand{\PsevenLedFrozH}{46}
\newcommand{\PsevenLedFrozM}{2}
\newcommand{\PsevenLedFrozN}{7}
\newcommand{\PsevenLedFrozO}{13}
\newcommand{\PsevenLedFrozR}{12}
\newcommand{\PsevenLedGateH}{0}
\newcommand{\PsevenLedGateM}{0}
\newcommand{\PsevenLedGateN}{0}
\newcommand{\PsevenLedGateO}{0}
\newcommand{\PsevenLedGateR}{2}
\newcommand{\PsevenLedReplH}{3}
\newcommand{\PsevenLedReplM}{0}
\newcommand{\PsevenLedReplN}{0}
\newcommand{\PsevenLedReplO}{0}
\newcommand{\PsevenLedReplR}{1}

\newcommand{\PsevenLoadNsLo}{14}
\newcommand{\PsevenLocalShareOneTwoEight}{0.128}
\newcommand{\PsevenLocalShareSixtyFour}{0.214}
\newcommand{\PsevenLocalShareTwoFiveSix}{0.035}
\newcommand{\PsevenLptEight}{1.073}
\newcommand{\PsevenLptFour}{1.025}
\newcommand{\PsevenLptFourteen}{1.121}
\newcommand{\PsevenLptSixteen}{1.196}
\newcommand{\PsevenMcnSlotsHi}{75}
\newcommand{\PsevenMcnSlotsLo}{36}
\newcommand{\PsevenNfPairedFiveMax}{0.73}
\newcommand{\PsevenNfRangeEight}{1.0}

\newcommand{\PsevenNfRangeThirtyTwo}{5.9}

\newcommand{\PsevenNfUnpairedThirtyTwo}{54}
\newcommand{\PsevenNoRedEight}{1.606}
\newcommand{\PsevenNonExpEightOneTwoEight}{23.4}
\newcommand{\PsevenNonExpEightTwo}{8.1}
\newcommand{\PsevenNonExpFourOneTwoEight}{7.1}
\newcommand{\PsevenNonExpFourTwo}{4.3}
\newcommand{\PsevenOccBoneEight}{4.85}
\newcommand{\PsevenOccBoneFour}{6.17}
\newcommand{\PsevenOccBoneSixteen}{3.42}
\newcommand{\PsevenOccHi}{1.007}
\newcommand{\PsevenOccLo}{0.991}
\newcommand{\PsevenOccMaxHi}{1.16}
\newcommand{\PsevenOccMaxLo}{1.00}
\newcommand{\PsevenOccN}{15}
\newcommand{\PsevenOccUnifBoneEight}{6.30}
\newcommand{\PsevenOccUnifBoneFour}{7.08}
\newcommand{\PsevenOccUnifBoneSixteen}{5.06}
\newcommand{\PsevenOneRedEight}{1.305}
\newcommand{\PsevenPairHi}{4.2}
\newcommand{\PsevenPairLo}{2.3}
\newcommand{\PsevenPlacementBestGain}{0.0746}
\newcommand{\PsevenPlacementLargestLoss}{0.3187}
\newcommand{\PsevenPreExHi}{1.47}
\newcommand{\PsevenPreExLo}{1.28}
\newcommand{\PsevenPreExtraHi}{0.23}
\newcommand{\PsevenPreExtraLo}{0.18}
\newcommand{\PsevenReplRows}{8 & 0.0 & 0.0 & 1.00/1.04 & 1.00/1.04 & 1.00/1.04 & 1.00/1.04 & 1.00/1.05 \\ 16 & 0.9 & 0.8 & 1.17/1.20 & 1.00/1.08 & 1.00/1.08 & 1.01/1.08 & 1.00/1.08 \\ 32 & 6.5 & 6.1 & 2.20/2.18 & 1.04/1.14 & 1.02/1.13 & 1.03/1.13 & 1.00/1.12 \\ 64 & 26.9 & 47.5 & 4.40/4.35 & 1.30/1.38 & 1.10/1.24 & 1.04/1.18 & 1.00/1.18 \\ 128 & 85.4 & 177.2 & 8.80/8.70 & 1.83/1.98 & 1.28/1.44 & 1.05/1.20 & 1.00/1.27 \\}

\newcommand{\PsevenRminRatioOneTwoEight}{2.1}
\newcommand{\PsevenRminRatioSixtyFour}{1.8}

\newcommand{\PsevenRminSixtyFour}{47.5}

\newcommand{\PsevenRouterStepGain}{3.10}

\newcommand{\PsevenRstarLayersSixteen}{31}
\newcommand{\PsevenRstarOneTwoEight}{85.4}

\newcommand{\PsevenRstarPerRankOneTwoEight}{0.67}
\newcommand{\PsevenRstarPerRankSixteen}{0.06}
\newcommand{\PsevenRstarPerRankSixtyFour}{0.42}
\newcommand{\PsevenRstarPerRankThirtyTwo}{0.20}
\newcommand{\PsevenRstarSixteen}{0.9}
\newcommand{\PsevenRstarSixtyFour}{26.9}
\newcommand{\PsevenRstarThirtyTwo}{6.5}
\newcommand{\PsevenSameHalfHi}{1.001}
\newcommand{\PsevenSameHalfLo}{0.994}
\newcommand{\PsevenScaleEight}{1.19}
\newcommand{\PsevenScaleOneTwoEight}{0.95}
\newcommand{\PsevenScaleThirtyTwo}{1.04}
\newcommand{\PsevenScaleTwo}{1.32}
\newcommand{\PsevenSlotFourteen}{1.094}
\newcommand{\PsevenT}{512}
\newcommand{\PsevenTestDocs}{128}

\newcommand{\PsevenTfourCvSlope}{1.42}
\newcommand{\PsevenTfourExp}{1.26}
\newcommand{\PsevenTfourK}{1.03}
\newcommand{\PsevenTfourMedHi}{1.29}
\newcommand{\PsevenTfourMedLo}{1.21}
\newcommand{\PsevenTfourSlopeEight}{1.06}
\newcommand{\PsevenTfourSlopeFour}{1.22}
\newcommand{\PsevenTfourSlopeSixteen}{1.32}
\newcommand{\PsevenTokSeqEightOneTwoEight}{38.2}
\newcommand{\PsevenTokSeqEightTwo}{101}
\newcommand{\PsevenTokSeqFourOneTwoEight}{80.7}
\newcommand{\PsevenTokSeqFourTwo}{153}
\newcommand{\PsevenTokTotEightOneTwoEight}{39{,}124}
\newcommand{\PsevenTokTotEightTwo}{1{,}610}
\newcommand{\PsevenTokTotFourOneTwoEight}{41{,}314}
\newcommand{\PsevenTokTotFourTwo}{1{,}223}
\newcommand{\PsevenTrExLinHi}{1.05}
\newcommand{\PsevenTrExLinLo}{0.94}
\newcommand{\PsevenTrExRebEightOTE}{2.56}
\newcommand{\PsevenTrExRebHi}{2.86}
\newcommand{\PsevenTrExRebLo}{1.02}
\newcommand{\PsevenTrHHi}{1.03}
\newcommand{\PsevenTrHLo}{0.96}
\newcommand{\PsevenTrLamHi}{1.09}
\newcommand{\PsevenTrLamLo}{0.98}
\newcommand{\PsevenTrivCarryIn}{0}
\newcommand{\PsevenTrivHoneNoHarm}{3}
\newcommand{\PsevenTrivLawIn}{1}
\newcommand{\PsevenTrivNcells}{4}

\newcommand{\PsevenUnitsOneTwoEight}{2.11}

\newcommand{\PsevenUnitsTwo}{1.52}
\newcommand{\PsevenWinDocRatio}{2.0}
\newcommand{\PsevenWinDocRatioSixteen}{2.5}

\newcommand{\PsevenWinEightTwoFiveSix}{0.110}

\newcommand{\PsevenWinThirtyTwoSixtyFour}{0.054}
\newcommand{\PsevenWinYone}{6.0}
\newcommand{\PsevenWinYtwo}{0.74}

\renewcommand{\PsevenLedFrozH}{70}
\renewcommand{\PsevenLedFrozR}{24}
\renewcommand{\PsevenLedFrozN}{7}
\renewcommand{\PsevenLedFrozDec}{96}
\renewcommand{\PsevenLedAllH}{79}
\renewcommand{\PsevenLedAllR}{43}
\renewcommand{\PsevenLedAllN}{7}
\renewcommand{\PsevenLedAllDec}{126}
\newcommand{\PsevenFrozTotal}{116}
\newcommand{\PsevenAllTotal}{146}
\newcommand{\PsevenEfourteenH}{24}
\newcommand{\PsevenEfourteenR}{12}
\newcommand{\PsevenEfourteenN}{0}
\newcommand{\PsevenXoneBH}{2}
\newcommand{\PsevenXoneBR}{10}
\newcommand{\PsevenXoneBN}{0}
\newcommand{\PsevenXoneH}{3}
\newcommand{\PsevenXoneN}{18}
\newcommand{\PsevenXoneLo}{0.25}
\newcommand{\PsevenXoneHi}{3.86}
\newcommand{\PsevenXoneSameH}{9}
\newcommand{\PsevenXoneSameN}{9}
\newcommand{\PsevenXoneSameInside}{81}
\newcommand{\PsevenXoneSameCells}{81}

\newtheorem{proposition}{Proposition}
\begin{document}
\title{RouteSizer: Sizing Wide Expert Parallelism from Routing Statistics in Mixture-of-Experts Inference}
\author{Dezhen~Lu,
        Runguo~Li,
        Zixiang~Ni,
        Yuchen~Tang,
        and~Jiaxing~Yang%
\IEEEcompsocitemizethanks{%
\IEEEcompsocthanksitem D. Lu is with the University of T\"ubingen, Germany. E-mail: dezhen.lu@student.uni-tuebingen.de (corresponding author).
\IEEEcompsocthanksitem R. Li is with the University of Illinois Urbana-Champaign, USA. E-mail: runguol2@illinois.edu.
\IEEEcompsocthanksitem Z. Ni is with Xi'an Jiaotong University, China. E-mail: nzx@stu.xjtu.edu.cn.
\IEEEcompsocthanksitem Y. Tang is with Zhejiang Sci-Tech University, China. E-mail: 2025337621094@mails.zstu.edu.cn.
\IEEEcompsocthanksitem J. Yang is with Fudan University, China. E-mail: 25213050443@m.fudan.edu.cn.}}
\IEEEtitleabstractindextext{%
\begin{abstract}
Mixture-of-experts serving spreads experts over many GPUs and sets redundancy, statistics windows and width by empirical constants.
We present RouteSizer, which predicts from routing statistics the load of the busiest rank, on which every layer waits, and the number
of experts a rank touches, and bounds replication; we validate it on recorded routes of Qwen3-30B-A3B, OLMoE-1B-7B and gpt-oss-20b
over three corpora and on an inference engine.
The main result is the busiest rank. A Monte Carlo estimate over the calibration routing distribution gives its excess load within a few percent
on a split-half check, and frozen checks of this load held on five further model--corpus pairs of two models and on all three corpora of a third.
This needs calibration and served traffic from the same corpus: calibrating on one corpus and serving another stayed within the frozen band on only
\PsevenXoneH{} of \PsevenXoneN{} ordered pairs. The distinct experts a rank touches are predicted within 2\% in every cell of the five pairs,
but not on one corpus of the third model.
It bounds the redundant experts needed for balance from both sides and quantifies the extra redundancy that the even splitting of engines needs.
It suggests that statistics windows count documents more than steps (longer documents also help, more than a frozen rule assumed), and the occupancy forms transfer to the engine.
A table maps each deployed constant to the routing statistic it depends on; width selection and the rearrangement period need more than
route statistics. A fixed replication margin failed on code prompts for two of the three models, and the cross-node transfer of the step-time law remains open; a ledger
reports every criterion with its outcome, including failures.
\end{abstract}
}
\maketitle
\IEEEdisplaynontitleabstractindextext
\IEEEpeerreviewmaketitle

\IEEEraisesectionheading{\section{Introduction}\label{sec:intro}}
\IEEEPARstart{E}{xpert} parallelism (EP) places the experts of a mixture-of-experts (MoE) layer on different GPUs and exchanges tokens
between them at every layer. Production deployments push the width far: DeepSeek's report describes decode at EP320 and prefill at
EP32~\cite{deepseekv3}, and the open-sourced DeepInfer documentation recommends EP64--128 for decode with a quarter of a redundant expert per
GPU, statistics windows of 100 and 1000 steps and rearrangement every 1000 or 10000 steps~\cite{deepinfer}. Each of these is an empirical
constant. This paper shows that several of them follow from routing statistics. We call the resulting forms and estimators \emph{RouteSizer}: from a model's
recorded routes it predicts the busiest rank's load and occupancy, bounds replication and guides the statistics window for a target width.
Width and the rearrangement period also need timings and heat drift that recorded routes do not give. We test each form against measurements.

Four quantities enter a decode step of wide EP: the number of distinct experts a rank touches (\emph{occupancy}), which sets weight traffic;
the load of the busiest rank (\emph{extreme}), which sets expert compute because every layer waits for its slowest rank; the bytes exchanged;
and the attention side, which data parallelism synchronises once per layer. Our contributions are:
\begin{itemize}
\item The busiest rank's load as an expected maximum over the routing distribution, its split into quenched, document and annealed parts, and
a one-statistic rule for the fluid imbalance of a contiguous placement (Section~\ref{sec:routing}).
Frozen checks of this load held when calibration and served traffic came from the same corpus, and mostly failed when they did not
(Sections~\ref{sec:p7e8} and~\ref{sec:p7e14}).
\item A closed form for occupancy under skewed routing, accurate to \PsevenOccLo--\PsevenOccHi{} of measurement (on a third model it was off by up to 4.5\% on one corpus, Section~\ref{sec:p7e14}). It shows weight traffic per
GPU falling with width earlier than the uniform-routing model suggests (Section~\ref{sec:routing}).
\item Bounds on replication: $R^*(N)\le R\le N-1$ under proportional splitting, an empirical multiple under the even splitting engines use, and
the slot cost of the upper bound (Section~\ref{sec:placement}).
\item Evidence that a statistics window is better counted in documents than in steps, and that non-divisible widths need no
extra redundancy (Section~\ref{sec:placement}).
\item A test on GPUs in which the routing forms transfer to the engine and the occupancy effect appears in three of four cells (post hoc; within restart variance at 8 ranks). A step-time law calibrated on one node missed two in separate servers. A frozen rerun within one server leaves that transfer unresolved, because a single restart moves a step by as much (Section~\ref{sec:gpu}).
\item A ledger of every registered criterion with its frozen prediction and outcome, including those that failed, got no data or have not run (Section~\ref{sec:ledger}).
\end{itemize}

\paragraph*{Kinds of evidence} We separate four. (a)~Rules written before the data existed: the five criteria of the first routing analysis
(Table~\ref{tab:eone}, Section~\ref{sec:placement}); three of them failed and are marked. (b)~Rules written before a computation but after earlier
analyses of the same recorded routes: every other CPU rule, and the cross-corpus rule X1 on the two models of P7E8. The other CPU rules use one set
of routes, and none of them was hash-frozen.
(c)~Post hoc: comparisons, forms and constants chosen after seeing results, each labelled. This includes the verdicts of the first GPU batch: its
hash-frozen gates yielded no data, and it was scored under later amendments. (d)~Hash-frozen batches scored by their own rules: the GPU rerun P7E3,
the routing rules P7E8 on two models and three corpora and P7E14 on a third model, and two checks, CT-11 and CT-12; where a scorer printed a verdict on empty cells we report no data.
Further frozen batches have no retrieved result or have not run. Table~\ref{tab:ledger} in Section~\ref{sec:ledger} lists every batch with its frozen predictions
and outcomes, including the ones that failed.

\section{A decode step waits for its busiest rank}\label{sec:law}
In a decode step each data-parallel (DP) rank holds $B$ sequences. At each MoE layer the rank's tokens are dispatched to the ranks that hold
their selected experts, expert GEMMs run, and the outputs are combined. Table~\ref{tab:notation} collects the notation. We take EP width equal
to DP width. With $W_e$ bytes per expert, HBM bandwidth $\beta$, per-token expert work $f_e$ and GEMM rate $\gamma$, an expert that receives
$t$ tokens costs about $(W_e/\beta)\max(1,t/t^*)$ with the kink $t^*=\gamma W_e/(\beta f_e)$: below $t^*$ tokens its GEMM is bound by loading
its weights. Each layer waits for its busiest rank, so
\begin{equation}\label{eq:law}
T_{\mathrm{step}}=a+T_{\mathrm{attn}}+\frac{W_e}{\beta}\sum_l\max_r S_{lr}+C_{\mathrm{comm}},
\end{equation}
where $S$ is one of two forms: per expert, $Q_{lr}=\sum_{e\in r,\,t_{le}>0}\max(1,t_{le}/t^*)$, or additive, $A_{lr}=H_{lr}+L_{lr}/t^*$ (load
every expert that is hit, then compute on all $L_{lr}$ tokens of the rank). Both reduce to the occupancy $H_{lr}$ when every expert receives
few tokens, and to the load $L_{lr}/t^*$ when all receive many. For the exchange we take the form measured for intra-node expert-parallel
dispatch, $t=A+b\,T$ per layer and phase, with $T$ tokens per rank. In our measurements on one B300 node with four GPUs (UCCL-EP~\cite{ucclep},
high-throughput intra-node path), frozen $(A,b)$ predicted all 12 configurations within 10\% at $T=512$ (single run), with $A=31$--$70$\,\textmu s
and $b=0.047$--$0.218$\,\textmu s per token at hidden size 7168. The form holds for $512\le T\le8192$; below that, some BF16 configurations miss by
up to 23\%, in either direction. An independent one-sided all-to-all on eight B300 GPUs shows the same shape~\cite{nvlinkonesided}. This evidence
is from B300, not from the GH200 nodes of Section~\ref{sec:gpu}. Our engine uses NCCL allgather--reducescatter, and its decode batches ($B\le128$)
lie below the domain, so we do not fit $C_{\mathrm{comm}}$. The B300 values fit under the measured $N=4$ step times only for the
cheapest configurations, where communication would take 68\% of the step at $B=2$. The intercept therefore does not transfer. Under
allgather--reducescatter, the volume each rank exchanges does not depend on placement, so the byte term cancels in placement differences. Placement enters only through waiting for the slowest rank, which Eq.~\eqref{eq:law} already charges. The law assumes that communication does not
overlap computation; under dual-batch overlap only the exposed part of dispatch would count~\cite{ncclepoffload}.
Which copies can overlap at all depends on the copy path. We ran a separate frozen micro-benchmark on one GH200 (a single run, CUDA 13.2; outside the registered runs of this paper). A same-device
device-to-device \texttt{cudaMemcpyAsync} ran on the SMs: it waited behind a kernel that filled every SM, and next to a GEMM chain it alternated with the GEMM kernels, so a 1\,GiB copy slowed the chain 2.86-fold.
A host-to-device copy, and a batched copy flagged to prefer overlap with compute, finished while every SM was busy; the flagged copy slowed the GEMM chain by 0.15\%, but moved about 330\,GB/s against about 1.77\,TB/s on the SMs.
Packing and unpacking on one GPU therefore add to the step, and only transfers that leave the device are candidates for overlap.
Section~\ref{sec:routing} predicts $H$ and $L$ from routing statistics.
Section~\ref{sec:gpu} fits $c=W_e/\beta$ and $t^*$ at $N=4$ and predicts $N=8$.

\begin{table}[t]\centering\caption{Notation.}\label{tab:notation}\footnotesize
\begin{tabular}{@{}l>{\raggedright\arraybackslash}p{6.6cm}@{}}\toprule
$N$, $B$ & EP (and DP) width; tokens per rank per step\\
$E$, $k$, $l$ & experts per layer; experts per token; layer\\
$\pi_{le}$ & probability a token selects expert $e$ at layer $l$; $\sum_e\pi_{le}=k$\\
$p_{e}$ & assignment share of $e$ in a layer, $\pi_{le}/k$; $\sum_e p_e=1$\\
$H_{lr}$, $L_{lr}$ & distinct experts hit, and token--expert assignments, on rank $r$\\
$\lambda$ & imbalance: $\sum_l\max_r L_{lr}/\sum_l\overline{L_l}$\\
$R$ & redundant expert copies per layer beyond $E$\\
$C$, $W$ & documents, and tokens per document, in a statistics window\\
\bottomrule\end{tabular}\end{table}

\section{Routing statistics predict occupancy and the busiest rank}\label{sec:routing}
\paragraph*{Data} We recorded routes of Qwen3-30B-A3B ($E=\PsevenE$, $k=\PsevenK$, \PsevenL{} MoE layers) on \PsevenDocs{} WikiText documents of \PsevenT{}
tokens on one GH200. The first half of the documents calibrates ($\pi$, shares, placements), and the second half tests. A decode batch
takes each token from a random position in a test document, drawing documents without replacement while the batch has at most \PsevenTestDocs{}
tokens and with replacement beyond. A prefill chunk takes $B$ contiguous tokens from one document.

\subsection{Occupancy follows a closed form}
\begin{figure}[t]\centering\includegraphics[width=\columnwidth]{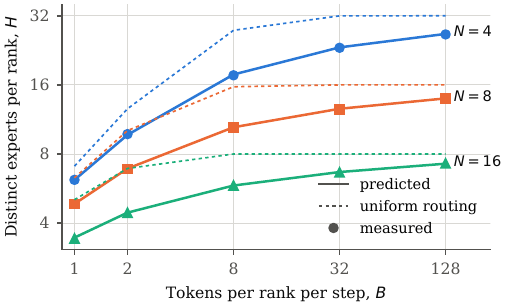}
\caption{Occupancy under real routing against Proposition~\ref{prop:occ}, and the uniform-routing form. Test documents; contiguous placement.}\label{fig:occ}\end{figure}

\begin{proposition}\label{prop:occ}
If the $NB$ tokens of a step select experts independently, then $\mathbb{E}[H_{lr}]=\sum_{e\in r}\big[1-(1-\pi_{le})^{NB}\big]$. Under uniform
routing this is approximately $(E/N)(1-e^{-s})$ with saturation $s=NBk/E$.
\end{proposition}
This is the classical occupancy computation; what is new here is the comparison with real routes.
\begin{IEEEproof}
Expert $e$ is missed with probability $(1-\pi_{le})^{NB}$; sum over $e\in r$ by linearity. Only the marginals $\pi_{le}$ enter, so the
dependence among the $k$ experts of one token does not matter. With $\pi_{le}=k/E\ll1$, $(1-k/E)^{NB}\approx e^{-s}$.
\end{IEEEproof}
Measured over predicted occupancy is \PsevenOccLo--\PsevenOccHi{} in all \PsevenOccN{} configurations ($N\in\{4,8,16\}$, $B\in\{1,\dots,128\}$;
Fig.~\ref{fig:occ}). At one token per rank the measured occupancy falls from \PsevenOccBoneFour{} to \PsevenOccBoneEight{} and
\PsevenOccBoneSixteen{} experts as $N$ grows from 4 to 16, below the uniform-routing values (\PsevenOccUnifBoneFour, \PsevenOccUnifBoneEight,
\PsevenOccUnifBoneSixteen). With skewed routing, wide EP cuts weight traffic per GPU earlier than the uniform model suggests. Our plan had said
occupancy would stay flat with $N$ for $s<1$; that holds only in the uniform limit. The busiest rank's occupancy is what Eq.~\eqref{eq:law}
charges, and it exceeds the largest per-rank expectation (measured over predicted \PsevenOccMaxLo--\PsevenOccMaxHi), as
$\mathbb{E}[\max]\ge\max\mathbb{E}$ requires. We ran a frozen check on routes re-recorded on another GPU type (B300), using 16 documents disjoint
from the calibration set and up to 16 tokens per step. Proposition~\ref{prop:occ} underestimates the mean occupancy of a rank by less
than 1\% (measured over predicted \PsevenCTJoneLo--\PsevenCTJoneHi), while the uniform form overestimates it by \PsevenCTUnifOverLo--\PsevenCTUnifOverHi\%. The independent-token Monte Carlo of the
next subsection predicts the busiest rank's occupancy there with measured excess over the mean \PsevenCTJtwoLo--\PsevenCTJtwoHi{} times the predicted excess, where
$\max_r\mathbb{E}[H_{lr}]$ falls \PsevenCTNaiveShortLo--\PsevenCTNaiveShortHi\% short of the measured busiest rank.

\subsection{The busiest rank is an expected maximum}
Decode tokens come from different documents and are close to independent, so the vector of rank loads is a sum of $NB$ independent vectors whose
law we take from calibration tokens. $\mathbb{E}[\max_r L_{lr}]$ has no general closed form. We estimate it by Monte Carlo over that law, which
assumes nothing about its shape, and call the result the \emph{independent-token} prediction. As $B\to\infty$ it tends to the \emph{fluid} limit,
set by the shares alone. Measured over predicted decode excess $\lambda-1$ is \PsevenDecExLo--\PsevenDecExHi{} in \PsevenDecN{} configurations
(Table~\ref{tab:eone}), inside the band of 0.8--1.25 set in advance. The prediction is built on the calibration half and the measurement on the
test half, so the ratio includes the drift of the shares between the halves: at $N=16$ the fluid limit is \PsevenFluidCalSixteen{} on the calibration
half and \PsevenFluidTestSixteen{} on the test half. Table~\ref{tab:eone} lists the test-half limit, which every measured decode value exceeds, as
$\mathbb{E}[\max]\ge\max\mathbb{E}$ requires. Post hoc, with the independent-token prediction rebuilt from the test half, measured over predicted
excess is \PsevenSameHalfLo--\PsevenSameHalfHi; this is a check of the estimator in sample, not a prediction. The Gaussian form
$\max_r\mu_{lr}+\bar\sigma_l\sqrt{2\ln N}$ recovers \PsevenGaussLo--\PsevenGaussHi{} of the excess. We had predicted that it would be off by more
than 10\% in at least three of the six cells at $N\le8$; it was in none, so that prediction failed and the asymptotic form is usable here.
On the five new model--corpus pairs of Section~\ref{sec:p7e8}, the frozen rule that all nine of its cells fall in 0.9--1.0 was refuted in \PsevenEeGoneRefPairs;
\PsevenEeGoneBadBtt{} of the \PsevenEeGoneBadN{} cells outside the band are at $B=32$, on both sides of it.
All of this calibrates and tests on one corpus; Section~\ref{sec:p7e14} calibrates on one corpus and tests on another.

\begin{table}[t]\centering\caption{Imbalance $\lambda$ under contiguous placement: fluid limit (test half), independent-token prediction (calibration half), measured decode and prefill (test half). Here $B$ is the total number of tokens in a step.}\label{tab:eone}\footnotesize
\begin{tabular}{rrcccc}\toprule
$N$ & $B$ & fluid & predicted & decode & prefill\\\midrule
\PsevenEoneRows
\bottomrule\end{tabular}\end{table}

The fluid excess itself follows one statistic. Let $\mathrm{CV}$ be the coefficient of variation of the rank loads in a layer, and $e(N)$ the
expected maximum of $N$ standard normals (1.03, 1.42, 1.77 at $N=4,8,16$). Extreme-value reasoning then gives $\lambda_l-1\approx\mathrm{CV}_l\,e(N)$. We
wrote this form down before computing it, after the first analysis of the same routes, with a test on the exponent of $\mathrm{CV}$: linear if in $[0.8,1.25]$, quadratic if in $[1.7,2.3]$. The pooled
log-log slope on $\mathrm{CV}$ alone is \PsevenTfourCvSlope, in neither band, because $e(N)$ changes across widths; within one width it is
\PsevenTfourSlopeFour, \PsevenTfourSlopeEight{} and \PsevenTfourSlopeSixteen, so the last is also outside the band. Against $\mathrm{CV}\,e(N)$ the
pooled slope is \PsevenTfourK. The coefficient of one is missed: the median of the excess over $\mathrm{CV}\,e(N)$ is \PsevenTfourMedLo--\PsevenTfourMedHi{}
by width, and a pooled fit gives $\lambda_l-1\approx\PsevenTfourExp\cdot\mathrm{CV}_l\cdot e(N)$, so rank loads are not independent Gaussians. The
form is still what a planner needs: it prices the imbalance that rebalancing starts from with a single per-layer statistic.

\subsection{Prefill imbalance comes from document skew}
Prefill chunks exceed the independent-token prediction by \PsevenPreExLo--\PsevenPreExHi$\times$ because the tokens of one chunk come from few
documents. To split the prefill excess over decode (\PsevenPreExtraLo--\PsevenPreExtraHi{} at $N=8$), we draw the same number of tokens without
replacement from one document's positions. This keeps the document's heat vector, breaks contiguity and needs no estimate of that vector. (The
two estimators we tried first bracket the answer, \PsevenDocCvLo{} cross-validated and \PsevenDocNaiveHi{} from the first half of the document.)
Document-level skew carries \PsevenDocShareSixtyFour, \PsevenDocShareOneTwoEight{} and \PsevenDocShareTwoFiveSix{} of the extra at chunks of 64,
128 and 256 tokens ($\pm$\PsevenDocShareCiHalf, 90\% bootstrap), against a planned bar of 0.80, so the smallest chunk misses narrowly. Its
imbalance stays at \PsevenDocShufLbLo--\PsevenDocShufLbHi{} across chunk sizes, as a quenched term should. The remainder is sub-document
contiguity and shrinks with the chunk (\PsevenLocalShareSixtyFour, \PsevenLocalShareOneTwoEight, \PsevenLocalShareTwoFiveSix). Prefill imbalance
therefore does not average out with larger chunks and is not a token-level fluctuation: placement fixed on population statistics cannot remove it,
only replication or per-batch rerouting can.

\section{Replication is bounded on both sides, and windows count documents}\label{sec:placement}
\subsection{Even splitting needs up to twice the lower bound}
Contiguous placement at $N=8$ leaves an imbalance of \PsevenContEight; longest-processing-time (LPT) placement, with no copies, brings it to
\PsevenLptEight{} at $B=512$ (\PsevenLbZrTestEight{} in the fluid limit; a comparison chosen post hoc). Replicating hot experts without re-placing the rest is much weaker: one copy each of the eight hottest experts of a layer, on the least-loaded ranks, reaches
only \PsevenOneRedEight{} from \PsevenNoRedEight{} ($B=256$). We had predicted 1.15--1.30 without copies and 1.05--1.10 with them; both
intervals were missed. Copies become necessary once a share exceeds $1/N$.

\begin{proposition}\label{prop:r}
Call a placement balanced if each rank serves $1/N$ of a layer's tokens, and let $R^*(N)=\sum_e\big(\max(\lceil p_eN\rceil,1)-1\big)$.
(a) Every balanced placement has $R\ge R^*$. (b) $R^*\le N-1$ for every share vector. (c) If tokens may be split among copies in arbitrary
proportions and ranks may hold different numbers of experts, a balanced placement with $R\le N-1$ always exists.
\end{proposition}
Parts (a) and (b) are pigeonhole counts and (c) is McNaughton's rule; the content is in applying them to replica counts.
\begin{IEEEproof}
(a) With $m_e$ copies, some copy serves at least $p_e/m_e$, which must be at most $1/N$, so $m_e\ge\lceil p_eN\rceil$. (b) Each term is strictly
below $p_eN$ when $p_e>0$ and zero otherwise, so $R^*<\sum_ep_eN=N$, and $R^*$ is an integer. (c) Lay the shares end to end on $[0,1)$ in any order
and cut at $i/N$, $i=1,\dots,N-1$ (McNaughton's wrap-around rule~\cite{mcnaughton}). Rank $i$ takes the $i$-th interval. Each cut adds at
most one copy.
\end{IEEEproof}

\begin{figure}[t]\centering\includegraphics[width=\columnwidth]{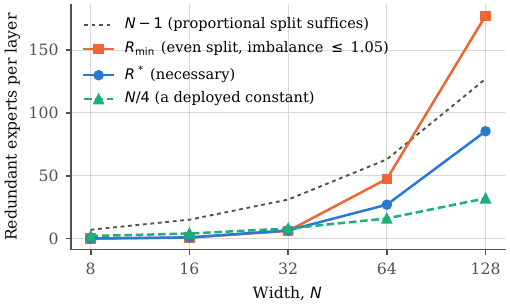}
\caption{Redundant experts per layer, mean over \PsevenL{} layers. $R_{\min}$ is found greedily, so it is an upper estimate of the even-split minimum.}\label{fig:repl}\end{figure}

Proposition~\ref{prop:r} leaves a gap: engines split evenly (vLLM picks a copy by hash) and give every rank the same slot count. Averaged over
layers, $R^*$ is zero at $N\le8$, \PsevenRstarSixteen{} at 16 (positive in \PsevenRstarLayersSixteen{} of \PsevenL{} layers),
\PsevenRstarThirtyTwo{} at 32, \PsevenRstarSixtyFour{} at 64 and \PsevenRstarOneTwoEight{} at 128. Table~\ref{tab:repl} and
Fig.~\ref{fig:repl} compare placements under these engine rules (\texttt{cpu\_e6.py}). Before this run, with the $R^*$ values already known, we wrote down the rule that $R^*$ is sufficient at a width if
LPT over its copies reaches at most 1.05 on calibration shares. On calibration shares it is sufficient at 16 and 32 and not at 64, as predicted for 16 and 64. On test
shares the same placements leave \PsevenLbRsTestSixteen{} and \PsevenLbRsTestThirtyTwo{} at 16 and 32, so from 16 ranks on no placement reaches 1.05 on unseen documents. At 64 it
reaches \PsevenLbRsCalSixtyFour, and the smallest $R$ found greedily to reach 1.05 is $R_{\min}=\PsevenRminSixtyFour$, \PsevenRminRatioSixtyFour{} times
$R^*$ (\PsevenRminRatioOneTwoEight{} times at 128). At 64 and 128 the even-split count is about twice the lower bound, and at 128 it exceeds $N-1$, the
count that suffices under proportional splitting. That excess is the cost of even splitting.

The upper bound has its own price. Wrap-around placement with the shares sorted puts all cold experts together: its fullest rank holds
\PsevenMcnSlotsLo--\PsevenMcnSlotsHi{} experts on average, against 1--16 slots for an equal division. Where HBM limits the slots of a rank, that form
cannot be used as is. Proposition~\ref{prop:r}(c) holds for any order, and we did not search for one that keeps slots near equal. Neither form removes the imbalance on unseen documents: at $N=64$ and an
exact balance on calibration shares, the test imbalance is \PsevenLbMcTestSixtyFour, which is the drift between two document samples. Past that
point, copies do not help, and at $N\le 32$ all placements with enough copies already sit there.

The quarter-per-GPU constant is a fixed line in this picture. $R^*/N$ is \PsevenRstarPerRankSixteen, \PsevenRstarPerRankThirtyTwo,
\PsevenRstarPerRankSixtyFour{} and \PsevenRstarPerRankOneTwoEight{} at 16, 32, 64 and 128, so $R=N/4$ is at least the mean $R^*$ up to 32 ranks here. This is a reported comparison, not a rule that
was tested: on test shares $R=N/4$ leaves \PsevenLbNfTestSixteen{} and \PsevenLbNfTestThirtyTwo{} at 16 and 32, and at 64 it leaves
\PsevenLbNfCalSixtyFour{} already on calibration shares. These numbers belong to this model, where 64 ranks means 2 slots per rank. We do not claim the quarter is
wrong for models with more experts.

\begin{table}[t]\centering\caption{Fluid imbalance by placement, calibration/test shares. Copies are split evenly except in wrap-around (Prop.~\ref{prop:r}(c)).}\label{tab:repl}\scriptsize\setlength{\tabcolsep}{2.2pt}
\begin{tabular}{rrrccccc}\toprule
$N$ & $R^*$ & $R_{\min}$ & LPT, $R{=}0$ & $R{=}N/4$ & $R{=}R^*$ & $R{=}R_{\min}$ & wrap-around\\\midrule
\PsevenReplRows
\bottomrule\end{tabular}\end{table}

\subsection{Non-divisible widths showed no sawtooth on five of six pairs}
\begin{figure}[t]\centering\includegraphics[width=\columnwidth]{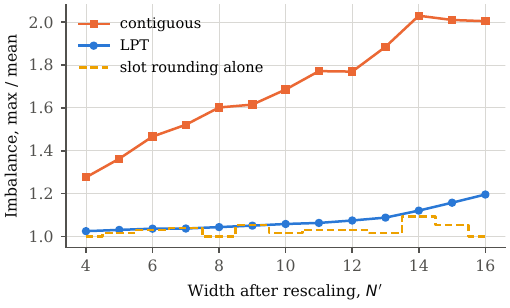}
\caption{Imbalance under rescaling, placement from calibration shares, evaluated on test shares. Rounding alone would give the dashed sawtooth.}\label{fig:saw}\end{figure}

After a failure, engines rescale EP to the healthy GPU count, and recent systems absorb the non-divisible width with redundant
experts~\cite{eep,elasticmoe}. With $E=128$ and $N'=14$ the slot-rounding factor is \PsevenSlotFourteen, but the imbalance under LPT placement rises
smoothly with $N'$ (\PsevenLptFour{} at 4 to \PsevenLptSixteen{} at 16) and is lower at 14 (\PsevenLptFourteen) than at 16: skew dominates rounding
(Fig.~\ref{fig:saw}). We had predicted a sawtooth; the opposite branch held.

\subsection{Windows count documents more than steps}\label{sec:window}
\begin{figure}[t]\centering\includegraphics[width=\columnwidth]{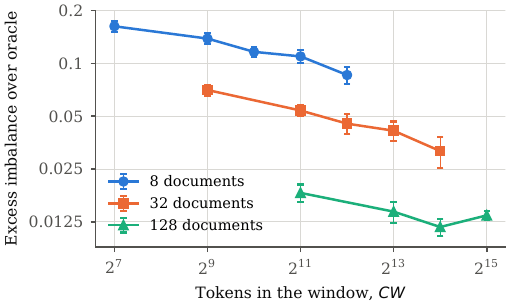}
\caption{Excess imbalance of a placement from a window, $N=8$, 20 draws, 90\% intervals. Curves separate by documents rather than collapsing on total tokens. The $C=128$ curve is biased low: its documents are those of the oracle.}\label{fig:win}\end{figure}

A placement computed from a window of $C$ documents and $W$ tokens each is noisier than one from the whole calibration half. Let $d(C,W)$ be the
excess of its test imbalance. If tokens were independent, $d$ would depend on $CW$ only, roughly as $(CW)^{-1/2}$. If document heat dominates, $d$ would
depend mostly on $C$. We wrote two rules before running: (Y1) at $N=8$, $d(8,256)\ge1.5\,d(128,16)$, both 2048 tokens; (Y2) saturation at fixed documents,
$d(8,512)/d(8,128)\ge0.8$, where independent tokens give 0.5. Y1 holds with a ratio of \PsevenWinYone, inflated because $C=128$ reuses every document of
the oracle. A post hoc comparison free of that overlap, $d(8,256)=\PsevenWinEightTwoFiveSix$ against $d(32,64)=\PsevenWinThirtyTwoSixtyFour$, gives
\PsevenWinDocRatio{} (\PsevenWinDocRatioSixteen{} at $N=16$), where documents alone predict 2 and tokens alone predict 1. Y2 fails its bar narrowly at
\PsevenWinYtwo: quadrupling the tokens per document still helps, but far less than quadrupling the documents (Fig.~\ref{fig:win}).

In serving terms, a window of $W$ steps at concurrency $C$ with requests that live $O$ steps sees about $C(1+W/O)$ documents. So a window in steps has no
fixed meaning: its value depends on concurrency and output length, and at low concurrency a long window from the same few requests adds little.

\subsection{Occupancy and decode load hold on two models and three corpora; five rules fail somewhere (P7E8)}\label{sec:p7e8}
The rules of this and the previous section were written on Qwen3-30B-A3B and WikiText. P7E8 froze eleven of them before any new route was recorded
and scored each on five new model--corpus pairs: Qwen3-30B-A3B on WildChat and MBPP, and OLMoE-1B-7B ($E=64$, $k=8$) on WikiText, WildChat and MBPP,
with 128 calibration and 128 test documents per pair. Routes were recorded on one GH200, the GPU type of the original recording. Re-recording the
first 16 original documents there reproduced every top-$k$ set (agreement 1.000, bar 0.99); on a B300 the same check gave 0.892, so routes are
reproducible on the same platform, not independent of the hardware. Table~\ref{tab:p7e8} gives each verdict.

\begin{table}[t]\centering\footnotesize\setlength{\tabcolsep}{2.5pt}
\caption{P7E8: frozen routing rules on five new model--corpus pairs (Q: Qwen3-30B-A3B, O: OLMoE-1B-7B; Wc: WildChat, Mb: MBPP, Wt: WikiText). Bold: refuted, with the measured value against the frozen bar. No rule got no data. R1, a code consistency check, holds on all five and is not listed.}\label{tab:p7e8}
\begin{tabular}{>{\raggedright\arraybackslash}p{2.75cm}cccccc}\toprule
Rule (bar) & Q-Wc & Q-Mb & O-Wt & O-Wc & O-Mb & held\\\midrule
O1 occupancy, 15 cells in 0.98--1.02 ($\ge12$) & \PsevenEeOOneQWc & \PsevenEeOOneQMb & \PsevenEeOOneOWt & \PsevenEeOOneOWc & \PsevenEeOOneOMb & \PsevenEeHeldOOne\\
O2 decode excess, 9 cells in 0.8--1.25 ($\ge7$) & \PsevenEeOTwoQWc & \PsevenEeOTwoQMb & \PsevenEeOTwoOWt & \PsevenEeOTwoOWc & \PsevenEeOTwoOMb & \PsevenEeHeldOTwo\\
O3 same-half $z\ge-3$ (9 of 9) & \PsevenEeOThreeQWc & \PsevenEeOThreeQMb & \PsevenEeOThreeOWt & \PsevenEeOThreeOWc & \PsevenEeOThreeOMb & \PsevenEeHeldOThree\\
P1 prefill/decode excess $>1.25$ ($\ge4$ of 6) & \PsevenEePOneQWc & \PsevenEePOneQMb & \PsevenEePOneOWt & \PsevenEePOneOWc & \PsevenEePOneOMb & \PsevenEeHeldPOne\\
G1 Gaussian/exact in 0.9--1.0 (9 of 9) & \PsevenEeGOneQWc & \PsevenEeGOneQMb & \PsevenEeGOneOWt & \PsevenEeGOneOWc & \PsevenEeGOneOMb & \PsevenEeHeldGOne\\
R2 $\lambda>1.05$ after LPT with $R^*$ & \PsevenEeRtwoQWc & \PsevenEeRtwoQMb & \PsevenEeRtwoOWt & \PsevenEeRtwoOWc & \PsevenEeRtwoOMb & \PsevenEeHeldRTwo\\
R3 $R_{\min}/\max(R^*,1)\ge1.5$ at $E/N\le2$ & \PsevenEeRthreeQWc & \PsevenEeRthreeQMb & \PsevenEeRthreeOWt & \PsevenEeRthreeOWc & \PsevenEeRthreeOMb & \PsevenEeHeldRThree\\
S1 $\lambda(14)-\lambda(16)\le0$ & \PsevenEeSoneQWc & \PsevenEeSoneQMb & \PsevenEeSoneOWt & \PsevenEeSoneOWc & \PsevenEeSoneOMb & \PsevenEeHeldSOne\\
W1 $d(8,256)/d(32,64)$ in 1.5--4.0 & \PsevenEeWoneQWc & \PsevenEeWoneQMb & \PsevenEeWoneOWt & \PsevenEeWoneOWc & \PsevenEeWoneOMb & \PsevenEeHeldWOne\\
W2 $d(8,512)/d(8,128)\ge0.7$ & \PsevenEeWtwoQWc & \PsevenEeWtwoQMb & \PsevenEeWtwoOWt & \PsevenEeWtwoOWc & \PsevenEeWtwoOMb & \PsevenEeHeldWTwo\\
\bottomrule\end{tabular}
\par\smallskip\raggedright\footnotesize Counts: cells inside the band. R2: smallest $\lambda$ over widths with $R^*>0$. R3: smallest ratio over the widths with $E/N\le2$.
\end{table}

Occupancy, decode excess, the replication need and the window slope hold on both models and all three corpora: all \PsevenEeOccCells{} occupancy cells are within 2\%,
all \PsevenEeDecCells{} decode-excess cells within 0.8--1.25, and $\lambda$ stays above 1.05 after LPT placement with $R^*$ redundant experts (lowest \PsevenEeRtwoMin). \PsevenEeRulesRefutedCap{} rules
are refuted on at least one pair, and we narrow the claims to the pairs where they held. The prefill rule P1 is refuted by Qwen3 on MBPP (\PsevenEePoneInQMb{} of \PsevenEePoneCellsQMb{} cells,
the \PsevenEePoneBadWordQMb{} at $B=128$ at \PsevenEePoneBadLoQMb--\PsevenEePoneBadHiQMb) and by OLMoE on MBPP (\PsevenEePoneInOMb{} of \PsevenEePoneCellsOMb, \PsevenEePoneBadLoOMb--\PsevenEePoneBadHiOMb). The Gaussian form G1 is refuted on \PsevenEeGoneRefPairs{} of the five pairs: Qwen3 on
WildChat (\PsevenEeGoneBadQWc), OLMoE on WikiText (\PsevenEeGoneBadOWt), WildChat (\PsevenEeGoneBadOWc) and MBPP (\PsevenEeGoneBadOMb); it held only for Qwen3 on MBPP and on the original
WikiText routes. The replication margin R3 is refuted by both MBPP pairs (\PsevenEeRthreeBadQMb{} at $N=\PsevenEeRthreeBadNQMb$, \PsevenEeRthreeBadOMb{} at $N=\PsevenEeRthreeBadNOMb$), the absence of a sawtooth S1 by OLMoE on WildChat
(\PsevenEeSoneBadOWc), and the window rule W2 by Qwen3 on WildChat (\PsevenEeWtwoBadQWc) and both MBPP pairs (\PsevenEeWtwoBadQMb, \PsevenEeWtwoBadOMb). Post hoc, and not tested: the prefill, replication-margin
and window rules fail on the code prompts of MBPP for both models. On the original pair, which every rule was written after seeing, all eleven hold; that
pair is a reference and is not counted. A local replay of the five new traces reproduced all 50 scientific verdicts. The Qwen3 S1 differences varied slightly between the archived x86 and local Arm analyses. The LPT implementation sorts tied calibration weights without an explicit expert-ID tie break. Both Qwen3 signs and the OLMoE--WildChat counterexample persisted. A second recording of the five pairs on another GH200 machine gave byte-identical route files, so every verdict repeats; this shows that the recording is deterministic there, not that the rules hold more widely.

\subsection{A third model, and calibration from another corpus (P7E14, X1)}\label{sec:p7e14}
P7E14 repeats P7E8 on a third model, gpt-oss-20b~\cite{gptoss} ($E=32$, $k=4$, 24 layers), on WikiText, WildChat
and MBPP, with 128 calibration and 128 test documents per corpus. The rules, thresholds, prompt builder, analysis and scorer are those of P7E8;
only the recorder changed, for the new architecture. They were hashed before any route of this model was recorded; gpt-oss-20b replaced a first
choice whose weights were not on the machine, before any route or result. Routes were recorded on one
RTX 6000D from the released MXFP4 weights dequantized to bf16 (the routing weights are not quantized), so the re-recording check of Section~\ref{sec:p7e8} does not apply. Table~\ref{tab:p7e14} gives each verdict.

Occupancy (O1) held on WikiText and MBPP and failed on WildChat, where 8 of 15 cells are within 2\% and measured over predicted reaches 1.045.
Decode excess (O2), the busiest-rank prediction, held on all three corpora with all 27 cells in the band (measured over predicted 0.91--1.01), as did
the same-half check (O3) and the Gaussian form (G1). The replication need (R2), the replication margin (R3) and the absence of a sawtooth (S1) held on
all three; the smallest $\lambda$ after LPT with $R^*$ copies is 1.052, against a bar of 1.05. The prefill rule P1 failed on WikiText and MBPP, where
prefill excess is 1.11--1.29 times decode excess against a bar of 1.25, and held on WildChat. The window rule W1 failed on MBPP (1.27) and W2 failed
on all three corpora (0.40--0.64). With the P7E8 pairs, W2 has now failed on six of eight: quadrupling the tokens per document cuts the excess
more than that rule assumed. W1, which compares equal token counts, held on seven of eight, so documents count more than tokens at equal size, but
a window does not saturate in tokens per document. In total 23 of the 30 criteria held.

\begin{table}[t]\centering\footnotesize\setlength{\tabcolsep}{3pt}
\caption{P7E14: the frozen rules of Table~\ref{tab:p7e8} on a third model (gpt-oss-20b). Bold: refuted, with the measured value
against the frozen bar; n.d.: no data. Entries are as in Table~\ref{tab:p7e8}.}\label{tab:p7e14}
\begin{tabular}{>{\raggedright\arraybackslash}p{3.6cm}cccc}\toprule
Rule (bar) & WikiText & WildChat & MBPP & held\\\midrule
O1 occupancy, 15 cells in 0.98--1.02 ($\ge12$) & 15 & \textbf{8} & 15 & 2/3\\
O2 decode excess, 9 cells in 0.8--1.25 ($\ge7$) & 9 & 9 & 9 & 3/3\\
O3 same-half $z\ge-3$ (9 of 9) & 9 & 9 & 9 & 3/3\\
P1 prefill/decode excess $>1.25$ ($\ge4$ of 6) & \textbf{0} & 6 & \textbf{1} & 1/3\\
G1 Gaussian/exact in 0.9--1.0 (9 of 9) & 9 & 9 & 9 & 3/3\\
R2 $\lambda>1.05$ after LPT with $R^*$ & 1.052 & 1.133 & 1.054 & 3/3\\
R3 $R_{\min}/\max(R^*,1)\ge1.5$ at $E/N\le2$ & 2.35 & 2.14 & 1.76 & 3/3\\
S1 $\lambda(14)-\lambda(16)\le0$ & -0.360 & -0.300 & -0.277 & 3/3\\
W1 $d(8,256)/d(32,64)$ in 1.5--4.0 & 2.30 & 2.23 & \textbf{1.27} & 2/3\\
W2 $d(8,512)/d(8,128)\ge0.7$ & \textbf{0.51} & \textbf{0.64} & \textbf{0.40} & 0/3\\
\bottomrule

\end{tabular}
\end{table}

A served workload need not match the calibration corpus. X1 asks whether calibration on one corpus predicts the busiest rank's decode excess on
another, with the estimator, cells and band of O2. For Qwen3 and OLMoE the routes had been recorded and analyzed before this rule was written
(class~B); for gpt-oss the rule was hashed before recording (class~F). With calibration and test from the same corpus, \PsevenXoneSameH{} of
\PsevenXoneSameN{} model--corpus pairs met the rule (\PsevenXoneSameInside{} of \PsevenXoneSameCells{} cells inside the band). Across corpora
\PsevenXoneH{} of \PsevenXoneN{} ordered pairs met it (Table~\ref{tab:x1}), and measured over predicted excess ranged from \PsevenXoneLo{} to
\PsevenXoneHi{}, so the error goes both ways. The busiest-rank prediction of this paper therefore needs calibration traffic of the same kind as the
served traffic.

\begin{table}[t]\centering\footnotesize\setlength{\tabcolsep}{3pt}
\caption{X1: measured over predicted decode excess with calibration on one corpus and test on another: cells inside 0.8--1.25 of 9, with the range.
Bold: fewer than 7 of 9. Below the rule: the same-corpus cases, for comparison.}\label{tab:x1}
\begin{tabular}{lccc}\toprule
Calibration $\to$ test & Qwen3 & OLMoE & gpt-oss\\\midrule
WikiText $\to$ WildChat & \textbf{0 (0.58--0.73)} & \textbf{1 (0.66--0.85)} & \textbf{0 (0.68--0.74)}\\
WikiText $\to$ MBPP & 9 (0.94--1.09) & \textbf{0 (2.01--3.05)} & \textbf{6 (0.73--0.93)}\\
WildChat $\to$ WikiText & \textbf{0 (1.29--1.70)} & \textbf{5 (1.13--1.42)} & \textbf{0 (1.26--1.35)}\\
WildChat $\to$ MBPP & \textbf{0 (1.37--1.83)} & \textbf{0 (2.51--3.86)} & 9 (0.97--1.24)\\
MBPP $\to$ WikiText & 9 (0.88--1.05) & \textbf{0 (0.32--0.49)} & \textbf{6 (1.08--1.37)}\\
MBPP $\to$ WildChat & \textbf{0 (0.55--0.69)} & \textbf{0 (0.25--0.38)} & \textbf{6 (0.74--0.96)}\\
\midrule
WikiText $\to$ WikiText & 9 (0.97--1.01) & 9 (0.98--1.00) & 9 (1.00--1.01)\\
WildChat $\to$ WildChat & 9 (0.95--1.00) & 9 (0.93--0.98) & 9 (0.91--0.94)\\
MBPP $\to$ MBPP & 9 (0.98--1.01) & 9 (0.99--1.00) & 9 (0.98--1.00)\\
\bottomrule

\end{tabular}
\end{table}

\section{Two CPU comparisons fall below the 10\% screening threshold}\label{sec:gates}
On held-out E1 routes at $B=32$, LPT reduced decode imbalance relative to the archived vLLM EPLB policy by at most \PsevenPlacementBestGain\% ($N=8$, $R=8$). Its largest change in magnitude was a \PsevenPlacementLargestLoss\% increase ($N=16$, $R=0$). The screen compared equal replica counts at $N=8,16$ and $R=0,N$. A second screen replayed conversation lengths at $N=8$ with 32 requests per rank on average. Assigning arrivals by projected attention cost reduced the modeled step by \PsevenRouterStepGain\% against shortest request count with random tie breaking. Both screens fell below their prespecified 10\% threshold on their CPU metrics. The archived vLLM client routes an unpinned request using waiting, running and client in-flight counts, a KV-pressure penalty on waiting requests, and a rotating scan order. The replay lacks those scheduler snapshots and draws arrivals and tie breaks from one random stream per seed. The gain relative to the deployed router remains unmeasured.

\section{On GPUs occupancy transfers, but the law's transfer across nodes is unresolved}\label{sec:gpu}
\subsection{Protocol}
\paragraph*{Setup} vLLM 0.31 serves Qwen3-30B-A3B with EP equal to DP on GH200 nodes (four GPUs per node, NVLink within a node, Slingshot between nodes). We run $N=4$ on one node and $N=8$ on two, using the allgather--reducescatter backend with the prefix cache off. Requests have 64 prompt and 256 output tokens, greedy, sent in waves of
$NB$, and each is pinned to a DP rank, so every rank decodes $B$ sequences per step. P7E1/E2 request 61 waves per cell ($B\le32$) or 31 waves ($B\ge128$), and the first
is discarded. At $N=8$ we had to disable buffer registration during CUDA graph capture (\texttt{NCCL\_GRAPH\_REGISTER=0},
\texttt{NCCL\_LOCAL\_REGISTER=0}) because capture otherwise fails on this fabric; this may add communication cost that $N=4$ does not see.

\paragraph*{Arms} We compare contiguous placement (\emph{linear}) against vLLM's rebalancing with no redundant experts (\emph{eplb-0}). At $N=4$, we also run rebalancing with $N$ redundant experts
(\emph{eplb-N}) and a second start of \emph{linear} to measure drift. Each rebalancing arm rearranges once before timing and not again, checked from the placement map.

\paragraph*{Measurement} The E1/E2 and E3 scorers keep the middle half of each wave's wall-time window. For each head-node rank file with at least 20 step calls in that window, they take the median gap between successive calls, then the median across those files. At $N=4$, $B=256$ with eplb-N, the mean client step was $\PsevenClientEngineMax\times$ the mean engine step. A recording hook stores each rank's per-expert
token counts in an untimed segment, so occupancy and load are measured on the engine's own decode routes. Metrics logging is off in timed segments.

\paragraph*{Amendments} Design, thresholds and code were hash-frozen before the runs. Three amendments followed after we had seen data:
\begin{itemize}
\item A1 retains the arm-wide identity, layout and decode checks through $B=128$. Failure of the decode check at $B=256$ excludes that routing cell. A1 also lowers the H2 calibration minimum from six differences to five and adds the capture setting above.
\item A2 reruns every compared arm within one allocation: across allocations we measured drifts of up to 1.3\% at $N=8$, as large as the effects.
\item A3 fixes a scorer crash and a tag race; it changes no verdict.
\end{itemize}
Under the frozen gates both hypotheses score \PsevenGpuFrozenHone; the verdicts below are under A1 and are post hoc. $B=256$ is reported, not scored.

\begin{table}[t]\centering\caption{Engine-side decode step time (ms) per rank batch $B$.}\label{tab:gpu}
\begin{tabular}{rccccc}\toprule
& \multicolumn{3}{c}{$N=4$} & \multicolumn{2}{c}{$N=8$}\\ \cmidrule(lr){2-4}\cmidrule(lr){5-6}
$B$ & linear & eplb-0 & eplb-N & linear & eplb-0\\ \midrule
\PsevenGpuRows
\bottomrule\end{tabular}\end{table}

\subsection{Results}
\paragraph*{Routing transfers} Measured on the engine, the load imbalance and the busiest-rank occupancy of every arm and batch are
\PsevenTrLamLo--\PsevenTrLamHi{} and \PsevenTrHLo--\PsevenTrHHi{} of the values computed from the WikiText routes of Section~\ref{sec:routing}. On the excess $\lambda-1$, the measure used for routes, contiguous
placement transfers (\PsevenTrExLinLo--\PsevenTrExLinHi) but the rebalanced arms do not: their engine excess is \PsevenTrExRebLo--\PsevenTrExRebHi{} times the
computed one, growing with $B$ (\PsevenTrExRebEightOTE{} at $N=8$, $B=128$; post hoc).

\paragraph*{Occupancy at small batches (H1, \PsevenGpuHone)} Both cost forms predict that rebalancing shortens the step at $B\in\{2,8\}$, where every expert
receives few tokens and only occupancy differs between placements. Linear minus eplb-0 is $\PsevenHOneFourTwo$ and $\PsevenHOneFourEight$\,\textmu s at $N=4$ (90\%
intervals \PsevenHOneFourTwoLo--\PsevenHOneFourTwoHi{} and \PsevenHOneFourEightLo--\PsevenHOneFourEightHi), $\PsevenHOneEightEight$\,\textmu s at $N=8$, $B=8$
(\PsevenHOneEightEightLo--\PsevenHOneEightEightHi), but $\PsevenHOneEightTwo$\,\textmu s at $N=8$, $B=2$ ($\PsevenHOneEightTwoLo$ to $\PsevenHOneEightTwoHi$): three of four
cells, the registered bar. In E3 server A the two $N=8$ point estimates changed sign (P7E3, below): \PsevenEtGTwo{} [\PsevenEtGTwoLo, \PsevenEtGTwoHi] at $B=2$ and \PsevenEtGEight{} [\PsevenEtGEightLo, \PsevenEtGEightHi] at $B=8$, with the $B=8$ interval spanning zero. These comparisons changed both the server starts and the placement protocol. Adding the difference between two $N=4$ server starts (at most \PsevenGpuDriftFullMax\%, entered as its half, \PsevenGpuDriftMax\%) to the
reference leaves all four signs and the verdict unchanged, but that term was measured at $N=4$ only. Post hoc, if we take the $N=8$ reference variance from the one restart P7E3 measured, the two $N=8$ cells have a relative $\sigma$ of \PsevenGuardRelSigEightTwo\% and \PsevenGuardRelSigEightEight\%, above the registered limit of \PsevenHoneSigmaMax\%, and H1 scores \PsevenGuardHoneExt. A scorer that requires the drift term at the same width gives no data. Three of four is therefore a count of signs, not a resolved effect at $N=8$. A predictor that says rebalancing never hurts scores the same, \PsevenTrivHoneNoHarm{} of 4 (post hoc). Redundant experts cost occupancy: eplb-N is slower than linear at $B\le8$ and faster only from $B=32$.

\begin{figure}[t]\centering\includegraphics[width=\columnwidth]{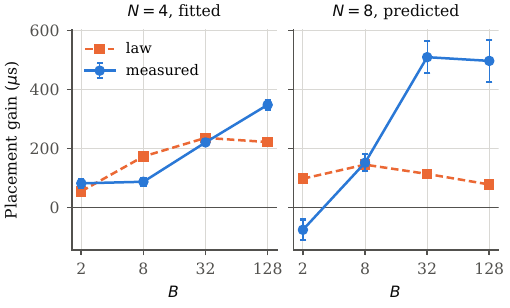}
\caption{Placement gain (linear minus eplb-0), 90\% intervals from wave noise. The law is fitted at $N=4$ on all placement differences, including eplb-N, and predicts $N=8$.}\label{fig:gain}\end{figure}

\begin{table}[t]\centering\caption{Placement gain against what changed: busiest-rank occupancy summed over layers, imbalance, the law's gain and the measured gain (\textmu s).}\label{tab:gain}\footnotesize\setlength{\tabcolsep}{3pt}
\begin{tabular}{lrrcrr}\toprule
$N$, arm & $B$ & $\Delta\sum\max H$ & $\lambda$ & law & measured\\\midrule
\PsevenGainRows
\bottomrule\end{tabular}\end{table}

\paragraph*{Transfer from 4 to 8 ranks (H2, \PsevenGpuHtwo)} We fit $c$ and $t^*$ on the \PsevenHtwoNcal{} placement differences at $N=4$. The form with the lower
calibration error is \PsevenHtwoForm{}, with $c=\PsevenHtwoC$\,\textmu s per expert load (1--3 times $W_e/\beta$, as expected) and $t^*=\PsevenHtwoTs$. That is the upper edge of the fitted grid (\PsevenHtwoTsGridLo--\PsevenHtwoTsGridHi), and every bootstrap resample returns it, so $t^*$ is not
identified. The design had placed $t^*=\gamma W_e/(\beta f_e)$ between \PsevenHtwoTsPriorLo{} and \PsevenHtwoTsPriorHi{} a priori and simulated \PsevenHtwoTsSimA{} and \PsevenHtwoTsSimB; the fit does not confirm a value. It says only that no kink is visible
at four ranks, where the expert part of the step is set by occupancy alone. The law then predicts the placement gain at
$N=8$ (Fig.~\ref{fig:gain}, Table~\ref{tab:gain}). Only \PsevenHtwoWithin{} of \PsevenHtwoNpred{} cells fall within the registered tolerance (the larger of 20\% and $2\sigma$): at
$B=32$ and 128 the measured gains (\PsevenHtwoMeasThirtyTwo{} and \PsevenHtwoMeasOneTwoEight{}\,\textmu s) are \PsevenHtwoMissLo--\PsevenHtwoMissHi$\times$ the predicted ones
(\PsevenHtwoPredThirtyTwo{} and \PsevenHtwoPredOneTwoEight). Calibrating on eplb-0 alone, which departs from the registered design, selects \PsevenHtwoRzForm{} with
$t^*=\PsevenHtwoRzTs$ and puts \PsevenHtwoRzWithin{} of 4 cells within tolerance (\PsevenHtwoRzVerdict). Either way, $t^*$ is not stable across calibration sets and the
$B=32$ cell is missed by a factor of three. The fit is loose already in calibration: at $N=4$ it gives \PsevenCalMissFourEightLaw\,\textmu s for eplb-0 at $B=8$
against \PsevenCalMissFourEightMeas{} measured, and \PsevenCalMissRnOTELaw{} against \PsevenCalMissRnOTEMeas\,\textmu s for eplb-N at $B=128$. Against trivial predictors (post hoc,
20\% clause only), the law is within 20\% in \PsevenTrivLawIn{} of \PsevenTrivNcells{} cells, and carrying the $N=4$ gains over unchanged in \PsevenTrivCarryIn. Post hoc, with the $N=8$ restart variance of P7E3 in the tolerance, \PsevenGuardHtwoExtInside{} of 4 cells fall inside, all by the $2\sigma$ clause, and H2 scores \PsevenGuardHtwoExt: the tolerance is then wider than the predictions.

\paragraph*{What the miss is not (exploratory)} Eq.~\eqref{eq:law} already charges each layer for its busiest rank, so straggling alone does not explain the gap. At $N=4$,
eplb-0 and eplb-N reach almost the same imbalance but differ in occupancy (Table~\ref{tab:gain}), so their difference isolates the cost per expert load:
$(\Delta T_0-\Delta T_N)/(\Delta H_0-\Delta H_N)=\PsevenPairLo$--$\PsevenPairHi$\,\textmu s across the four batches, consistent with the fitted \PsevenCalibC{} and the prior
2.4\,\textmu s. These are the same cells as the fit, so this is a check of consistency, not independent evidence. What remains after occupancy has no consistent sign below $B=128$,
and at $B=128$ is about \PsevenLoadNsLo\,ns per assignment and layer in both arms, as expected once hot experts pass the kink. This batch had no eplb-N arm at $N=8$, so the same separation cannot be
made there; P7E3 ran one in a restarted server (below). At fixed batch size the allgather--reducescatter model assigns the same payload to each placement (Section~\ref{sec:law}). Equal payload leaves exposed collective time and rank waiting undetermined. We lack arm-specific phase timings with sufficient coverage. P7E3 tests a separate candidate explanation, tile rounding in the fused MoE kernel.

\paragraph*{A frozen rerun within one server (P7E3)} To learn whether the miss is real and what makes it, we froze a second GPU batch (\PsevenEtGpuH\,GPU-hours) with eight rules (Table~\ref{tab:e3}). At both widths server A ran linear, eplb-0 and linear2 in sequence. At $N=4$ server D forced a 16-row tile. At $N=8$ server C supplied the separate default linear3 reference and server B ran eplb-N. The tested form, S, also charges each busiest rank for the padded tile slots of the fused MoE kernel. We chose it on the $N=4$ data after seeing the miss, so this is its first test. On new $N=4$ data S fell within tolerance in \PsevenEtVonenS{} of 4 cells, a same-width replication. At $N=8$ the client disconnected on wave 13 of 31 in A/linear2 at $B=32$. The server completed $B=128$. This left three complete paired cells, so the frozen verdict is no data; S is within tolerance in only \PsevenEtS{} of the \PsevenEtSn{} remaining cells and cannot pass (the per-expert form $Q$ in \PsevenEtQ, a per-block form in \PsevenEtKB; every cell counted inside is inside by the $2\sigma$ clause, none within 20\% of its prediction). By the reading we wrote in advance, $N=8$ stays unresolved and we do not search for another form. Forcing a 16-row tile at $N=4$ shortened the step by \PsevenEtBmTT\,\textmu s at $B=32$ and lengthened it by \PsevenEtBmOTE\,ms at $B=128$. S predicted \PsevenEtBmPredSTT\,ms and \PsevenEtBmPredSOTE\,ms shorter, so at $B=128$ it has the wrong sign. A per-block alternative predicted \PsevenEtBmPredKBOTE\,ms longer there. Neither form is named. At $N=8$ the report-only eplb-N contrast used the mean of A/linear and A/linear2 minus B/eplb-N. Half the C/linear3 versus A/linear difference entered its uncertainty in quadrature. The arm gained \PsevenEtRnTwo, \PsevenEtRnEight{} and \PsevenEtRnOneTwoEight\,\textmu s at $B=2$, 8 and 128 (90\% intervals [\PsevenEtRnTwoLo, \PsevenEtRnTwoHi], [\PsevenEtRnEightLo, \PsevenEtRnEightHi], [\PsevenEtRnOneTwoEightLo, \PsevenEtRnOneTwoEightHi]), where S predicted \PsevenEtRnPredTwo, \PsevenEtRnPredEight{} and \PsevenEtRnPredOneTwoEight. A one-GPU benchmark shows why a block form was plausible: a tile with one real token costs \PsevenEtVLo--\PsevenEtVHi\% of a full tile. The rules that would split kernel from communication time got no data: the phase hook recorded only \PsevenEtPhaseFwd{} forwards per segment, below the 20 per batch the rules need. For the cost per padded slot, \PsevenEtVfiveEmpty{} of \PsevenEtVfiveCells{} cells have no rows and the fifth has \PsevenEtVfiveRows, one forward step (\PsevenEtVfiveSlope\,ns per padded slot, $r^2=\PsevenEtVfiveRsq$). The frozen scorer printed ``refuted'' on this input. A guarded scorer written afterwards, which needs 20 forwards in every cell, gives no data, and Table~\ref{tab:e3} reports that.

The rerun also changes how the earlier $N=8$ numbers read. Within one server the gains at $B=2$, 8 and 128 are \PsevenEtGTwo, \PsevenEtGEight{} and \PsevenEtGOneTwoEight\,\textmu s (90\% intervals [\PsevenEtGTwoLo, \PsevenEtGTwoHi], [\PsevenEtGEightLo, \PsevenEtGEightHi], [\PsevenEtGOneTwoEightLo, \PsevenEtGOneTwoEightHi]), against $\PsevenHOneEightTwo$, \PsevenHOneEightEight{} and \PsevenHtwoMeasOneTwoEight{} with arms in separate servers. The $B=2$ change is a frozen verdict; the rest is post hoc. One restart moved the linear step by \PsevenEtShiftLo{} to \PsevenEtShiftHi\,\textmu s, the most at $B=32$ (\PsevenEtShiftTTpct\%), about the size of the earlier $B=32$ gain of \PsevenHtwoMeasThirtyTwo\,\textmu s; one segment of linear minus eplb-0 in the same server gives \PsevenEtGsegTT\,\textmu s there. At $B=128$ the observed shift was only \PsevenEtShiftOTE\,\textmu s. One restart contrast per batch cannot estimate the distribution of these shifts. Transfer from four to eight ranks remains unresolved.

\begin{table}[t]\centering\footnotesize\setlength{\tabcolsep}{3pt}
\caption{P7E3 by the frozen rules. Bold: a prediction that failed or got no data.}\label{tab:e3}
\begin{tabular}{p{3.7cm}>{\raggedright\arraybackslash}p{1.3cm}>{\raggedright\arraybackslash}p{2.8cm}}\toprule
Rule & Predicted & Outcome \\\midrule
Gates; tile sizes as intended & & yes \\
S within tolerance at $N=4$, $\ge3$ of 4 & supported & supported: \PsevenEtVonenS{} of 4 \\
S within tolerance at $N=8$ & supported & \textbf{no data: S \PsevenEtS, $Q$ \PsevenEtQ, block \PsevenEtKB{} of \PsevenEtSn{} cells} \\
Old $N=8$, $B=2$ sign within one server & not replicated & not replicated \\
Restart dominates in $\ge3$ of 4 batches & dominates & \textbf{no data (3 cells)} \\
Kernel share of the $B=128$ gain & kernel & \textbf{no data (phase record)} \\
Cost per padded slot, per-step fit & supported & \textbf{no data} (frozen scorer: refuted, on \PsevenEtVfiveEmpty{} empty cells of \PsevenEtVfiveCells) \\
16-row tile: both faster (S) or both slower & S & \textbf{mixed}; S has the wrong sign at $B=128$ \\
eplb-N at $N=8$, $B=128$ (report only) & & \PsevenEtRnOneTwoEight\,\textmu s; S: \PsevenEtRnPredOneTwoEight \\
One-token tile $\ge0.7$ of a full one & padded & padded: \PsevenEtVLo--\PsevenEtVHi\% \\
\bottomrule\end{tabular}
\end{table}

\paragraph*{Width across a node boundary (exploratory)} Table~\ref{tab:gpu} also shows what width bought here. Going from $N=4$ on one node to $N=8$ on two multiplies decode throughput
($NB/T_{\mathrm{step}}$, linear) by \PsevenScaleTwo, \PsevenScaleEight, \PsevenScaleThirtyTwo{} and \PsevenScaleOneTwoEight{} at $B=2$, 8, 32 and 128. Two independent $N=4$ units on
the same GPUs would deliver \PsevenUnitsTwo--\PsevenUnitsOneTwoEight{} times one $N=8$ unit, computed from the $N=4$ step time, provided the model fits on four GPUs, as it does here. The law's expert term falls with width, from \PsevenExpFourTwo{} to \PsevenExpEightTwo\,ms at $B=2$
and from \PsevenExpFourOneTwoEight{} to \PsevenExpEightOneTwoEight\,ms at $B=128$, though this is the term whose transfer is unresolved above. What grows is the rest, from \PsevenNonExpFourTwo{} to \PsevenNonExpEightTwo\,ms at $B=2$ and from
\PsevenNonExpFourOneTwoEight{} to \PsevenNonExpEightOneTwoEight\,ms at $B=128$. We chose this comparison after seeing the results. It confounds width with the node boundary, since a node has four GPUs, and with the capture setting that only $N=8$ had. It applies to this backend and
fabric, and says nothing about kernels that offload dispatch to the NIC. In serving terms, we report engine-side decode rates only, excluding prefill and client time, with 64 input and 256 output tokens per request and $NB$ requests in flight. Linear placement at $N=4$ decodes \PsevenTokSeqFourTwo{} tokens/s per sequence and \PsevenTokTotFourTwo{} tokens/s in total at $B=2$ (\PsevenInFlightFourTwo{} in flight), and \PsevenTokSeqFourOneTwoEight{} and \PsevenTokTotFourOneTwoEight{} at $B=128$ (\PsevenInFlightFourOneTwoEight{} in flight). At $N=8$ it decodes \PsevenTokSeqEightTwo{} and \PsevenTokTotEightTwo{} at $B=2$ (\PsevenInFlightEightTwo{} in flight), and \PsevenTokSeqEightOneTwoEight{} and \PsevenTokTotEightOneTwoEight{} at $B=128$ (\PsevenInFlightEightOneTwoEight{} in flight).

\subsection{Missing engine measurements}\label{sec:missing}
Table~\ref{tab:ledger} lists the pending criteria. P7E4--P7E6 and the P7E9 smoke runs were submitted to a GH200 cluster; no result has been retrieved. P7E4 separates width from the node boundary ($N=1,2,4$ on one node, $N=4$ as $2{+}2$ and $N=8$ as $4{+}4$ on two). P7E5 pairs every arm within each of five server starts. P7E6 records engine routes at $N=16,32$ with and without redundant slots and times $N=16$. P7E9 proposes direct exchange timing and a prefill measurement. Its criteria await a post-smoke freeze. The GH200 timing comparison spans $N=4$ on one node and $N=8$ on two.

P7E7 registered an $N=4$ calibration and an $N=8$ prediction on one B300 node. Its smoke attempts produced no timed waves. P7E13 targets eight GPUs in one NVLink domain for a separate, report-only series, capped at five server starts in one hour. At each start the policy hook restores the original layout after the EPLB arm. For $B=2,8$, each of the three arms requests eleven timed waves and discards the first. The driver takes each request's mean streamed inter-token gap over the middle half of its response, then the median across pinned requests within a wave. P7E1--E3 use engine-side timestamps. R1 averages the two linear arm means within a start. R2 is their reference minus the intervening EPLB mean, divided by the reference. Both require passing placement and pinned-decode checks and at most 0.5\% linear drift. Dispersion and a 90\% interval for the relative gain require at least two accepted starts. P7E13 has recorded zero starts and zero timed waves. R1 and R2 have no data at either batch size. The P7E7 criteria remain open.

\section{Every registered criterion and its outcome}\label{sec:ledger}
Table~\ref{tab:ledger} lists every batch of rules, in the order they were written. Of the hash-frozen criteria, \PsevenLedFrozDec{} have been decided: \PsevenLedFrozH{} held, \PsevenLedFrozR{} were refuted and \PsevenLedFrozM{} got a mixed reading; \PsevenLedFrozN{} got no data and \PsevenLedFrozO{} are open. Counting also the CPU rules that were written down but not hashed (classes A and B), \PsevenLedAllR{} of \PsevenLedAllDec{} decided criteria were refuted and \PsevenLedAllM{} were mixed. The full ledger has \PsevenAllTotal{} criteria and its hash-frozen subset has \PsevenFrozTotal{}. Every count is computed by scripts from the scorers' output files. Gates (sample sizes, smoke checks) and report-only items are not counted. One gate failed, the B300 smoke check of P7E8, and its routes were recorded on a GH200 instead. Thresholds of later batches that used earlier results say so in their registration, so those criteria confirm observed effects rather than predict new ones. The batches are not independent trials: the counts are an audit, not a multiplicity correction.

\begin{table*}[t]\centering\footnotesize\setlength{\tabcolsep}{3pt}
\caption{Registration ledger. Unit: one criterion. The ledger uses the guarded reading of P7E3 V5 (Table~\ref{tab:e3}). Report-only endpoints and run-admission checks are excluded. Class A: written before the data; B: written before the computation but after earlier analyses of the same routes, not hashed; F: hash-frozen. Mixed: a frozen three-way reading (partial, depends on configuration, mixed). Open: submitted with no result retrieved, or not run. Dates are 2026.}\label{tab:ledger}
\begin{tabular}{@{}>{\raggedright\arraybackslash}p{2.7cm}c>{\raggedright\arraybackslash}p{5.6cm}rrrrr>{\raggedright\arraybackslash}p{4.3cm}@{}}\toprule
Batch (written) & Cl. & Frozen predictions & held & ref. & mix. & no data & open & Outcome \\\midrule
E1 routes (22 Oct) & A & decode excess in 0.8--1.25 ($\ge7/9$); prefill/decode $>1.25$ ($\ge4/6$); Gaussian form off by $>10\%$ ($\ge3/6$); $\lambda$ at $N=8$ without copies in 1.15--1.30, with one copy each of the 8 hottest 1.05--1.10 & \PsevenLedEoneH & \PsevenLedEoneR & \PsevenLedEoneM & \PsevenLedEoneN & \PsevenLedEoneO & Gaussian usable (\PsevenEoneGaussOff/\PsevenEoneGaussCells{} off); \PsevenNoRedEight{} and \PsevenOneRedEight{} (Sec.~\ref{sec:placement}) \\
CPU forms (1 Nov) & B & occupancy flat for $s<1$; $R^*=0$ at $N\le16$, $>0$ at 64; sawtooth at $N'=14$; $\mathrm{CV}$ exponent band; document share $\ge0.80$ at chunks 64, 128, 256 & \PsevenLedCpuH & \PsevenLedCpuR & \PsevenLedCpuM & \PsevenLedCpuN & \PsevenLedCpuO & occupancy falls with $N$; $R^*>0$ at 16; no sawtooth; slope \PsevenTfourCvSlope; share \PsevenDocShareSixtyFour{} (partial), \PsevenDocShareOneTwoEight, \PsevenDocShareTwoFiveSix \\
CPU system screens (1 Nov) & B & $\ge10\%$ from static placement over vLLM's policy; $\ge10\%$ from a cost-balancing DP router & \PsevenLedGateH & \PsevenLedGateR & \PsevenLedGateM & \PsevenLedGateN & \PsevenLedGateO & best placement gain \PsevenPlacementBestGain\%; modeled router gain \PsevenRouterStepGain\% \\
Replication, windows (7 Nov) & B & $R^*$ sufficient at 16, not 64 (calibration shares); copy check; Y1 $d(8,256)\ge1.5\,d(128,16)$; Y2 $\ge0.8$ & \PsevenLedReplH & \PsevenLedReplR & \PsevenLedReplM & \PsevenLedReplN & \PsevenLedReplO & Y1 \PsevenWinYone{} (overlap bias); Y2 \PsevenWinYtwo \\
P7E1/P7E2 GPU (2 Nov) & F & H1 rebalancing shortens the step at $B=2,8$ ($\ge3/4$); H2 law fitted at $N=4$ predicts $N=8$ & \PsevenLedEtwelveH & \PsevenLedEtwelveR & \PsevenLedEtwelveM & \PsevenLedEtwelveN & \PsevenLedEtwelveO & frozen gates: no data; post hoc (A1): H1 \PsevenGpuHone, H2 \PsevenGpuHtwo{} \\
P7E3 GPU rerun (7 Nov) & F & S form at $N=4$ and $N=8$; old $N=8$ sign; restart dominance; kernel share; padded-slot cost; 16-row tile; one-token tile & \PsevenLedEthreeH & \PsevenLedEthreeR & \PsevenLedEthreeM & \PsevenLedEthreeN & \PsevenLedEthreeO & Table~\ref{tab:e3} \\
P7E8 routes (10 Nov) & F & 10 routing rules on each of 5 new model--corpus pairs (R1 code check excluded) & \PsevenLedEeightH & \PsevenLedEeightR & \PsevenLedEeightM & \PsevenLedEeightN & \PsevenLedEeightO & Table~\ref{tab:p7e8}; run 16 Nov \\
CT-11 (16 Nov) & F & on re-recorded Qwen3 routes: mean occupancy within 5\%, closer than the uniform form, busiest-rank excess in 0.8--1.25; on one-GPU OELLM records: mean occupancy, busiest rank & \PsevenLedCTelevenH & \PsevenLedCTelevenR & \PsevenLedCTelevenM & \PsevenLedCTelevenN & \PsevenLedCTelevenO & \PsevenCTJoneLo--\PsevenCTJoneHi; \PsevenCTJtwoLo--\PsevenCTJtwoHi{} (Sec.~\ref{sec:routing}); one GPU has no busiest rank \\
CT-12 (16 Nov) & F & B300 exchange intercept fits under the $N=4$ step; slope compatible & \PsevenLedCTtwelveH & \PsevenLedCTtwelveR & \PsevenLedCTtwelveM & \PsevenLedCTtwelveN & \PsevenLedCTtwelveO & intercept fits only the cheapest configurations (Sec.~\ref{sec:law}) \\
P7E4 (10 Nov) & F & $2{+}2$ slower than one node; $4{+}4$ slower than $2{+}2$ at every $B$; registration moves step $<1\%$ & \PsevenLedEfourH & \PsevenLedEfourR & \PsevenLedEfourM & \PsevenLedEfourN & \PsevenLedEfourO & submitted; no result \\
P7E5 (10 Nov) & F & S-form gain at $N=8$, five paired starts; gain at $B=2,8$; kernel share $>0.5$ & \PsevenLedEfiveH & \PsevenLedEfiveR & \PsevenLedEfiveM & \PsevenLedEfiveN & \PsevenLedEfiveO & submitted; no result \\
P7E6 (10 Nov) & F & replica mechanism; $\lambda$ with $R=N$ and $R=0$ within 0.03; gain at $N=16$ & \PsevenLedEsixH & \PsevenLedEsixR & \PsevenLedEsixM & \PsevenLedEsixN & \PsevenLedEsixO & submitted; no result \\
P7E7 (11 Nov) & F & $N=8$ paired gain at $B=2,8$; S calibrated at $N=4$ predicts $N=8$; per-GPU throughput ratio $>0.66$ & \PsevenLedEsevenH & \PsevenLedEsevenR & \PsevenLedEsevenM & \PsevenLedEsevenN & \PsevenLedEsevenO & not run (Sec.~\ref{sec:missing}) \\
X1, Qwen3 and OLMoE (14 Dec) & B & one corpus's calibration predicts another's busiest-rank decode excess (0.8--1.25, $\ge7/9$), 12 ordered pairs & \PsevenXoneBH & \PsevenXoneBR & 0 & \PsevenXoneBN & 0 & Table~\ref{tab:x1} \\
P7E14 routes (14 Dec) & F & the 10 routing rules of P7E8 on 3 corpora of a third model; the X1 rule on its 6 ordered pairs & \PsevenEfourteenH & \PsevenEfourteenR & 0 & \PsevenEfourteenN & 0 & Tables~\ref{tab:p7e14} and~\ref{tab:x1} \\
P7E9 (draft) & -- & exchange affine in $B$; $t_8/t_4\ge7/3$; exchange $\ge$ half of the $N=4\to8$ growth & \multicolumn{5}{c}{not counted} & smoke submitted; no result \\
P7E13 (17 Nov) & F & report only: linear reference and paired gain at $N=8$ on one node & \multicolumn{5}{c}{no criterion} & not run \\\midrule
Hash-frozen (F) & & & \PsevenLedFrozH & \PsevenLedFrozR & \PsevenLedFrozM & \PsevenLedFrozN & \PsevenLedFrozO & \\
All & & & \PsevenLedAllH & \PsevenLedAllR & \PsevenLedAllM & \PsevenLedAllN & \PsevenLedAllO & \\
\bottomrule\end{tabular}
\end{table*}

\section{Each deployed constant depends on a routing statistic}\label{sec:constants}
Table~\ref{tab:constants} collects the answers. The rearrangement period is absent: it needs the drift of heat over time, and a static corpus cannot give that.

\begin{table}[t]\centering\caption{Deployed constants and what they depend on, for this model and corpus.}\label{tab:constants}\footnotesize\setlength{\tabcolsep}{3pt}
\begin{tabular}{@{}>{\raggedright\arraybackslash}p{1.55cm}>{\raggedright\arraybackslash}p{3.3cm}>{\raggedright\arraybackslash}p{3.35cm}@{}}\toprule
Constant & Depends on & Measured here\\\midrule
Redundant experts & Shares above $1/N$ (lower bound $R^*$); split rule; slot limit & $R^*/N$: \PsevenRstarPerRankSixteen{} to \PsevenRstarPerRankOneTwoEight{} for $N=16$--128; even split needs up to \PsevenRminRatioOneTwoEight$\times$\\
Statistics window & Documents seen, $C(1+W/O)$, more than steps & At equal tokens, $4\times$ documents cut the excess \PsevenWinDocRatio$\times$ (post hoc); $4\times$ tokens per document leave \PsevenWinYtwo{} of it; the frozen saturation rule W2 failed on 6 of 8 model--corpus pairs\\
Width for decode & Occupancy gain against non-expert growth & Across two nodes, \PsevenScaleOneTwoEight--\PsevenScaleTwo$\times$ throughput for $2\times$ GPUs\\
Non-divisible width & Skew, not slot rounding & No sawtooth; no extra redundancy\\
Prefill placement & Document skew & \PsevenDocShareSixtyFour--\PsevenDocShareTwoFiveSix{} of the excess; replicate or reroute\\
\bottomrule\end{tabular}\end{table}

\section{Related work}
\paragraph*{Wide-EP deployments} DeepSeek-V3 decodes at EP320 and prefills at EP32~\cite{deepseekv3}; its production overview reports EP144 decode units of 18 nodes and EP32 prefill
units of 4 nodes, with 32 redundant experts~\cite{dsday6}. DeepInfer states the design as two rules, the smallest EP that HBM allows for prefill and the largest available for decode, and
fixes the redundancy, statistics windows and rearrangement periods as constants~\cite{deepinfer}. CloudMatrix384 runs EP320 over a unified bus~\cite{cloudmatrix,xdeepserve}. These systems
report what works. We derive what their replica and window constants depend on, without recovering their values, which belong to other models. We also report one case, across a node boundary with
a different backend, where the decode rule did not pay.

\paragraph*{Load balance and placement} That the busiest rank sets the MoE block time is common ground. TEMPO models each GPU as max-affine in its token and expert counts and treats the block
as a makespan~\cite{tempo}, which is our $Q$ form. PROBE writes the block as the maximum compute plus the maximum transfer~\cite{probe}. METRO observes that memory-bound decode cost follows the
number of activated experts per GPU, not tokens~\cite{metro}, which is our occupancy term. All three take the maximum from measurement. CRAFT replicates experts per layer by cost~\cite{craft},
LLEP reroutes overflowing tokens with their weights~\cite{llep}, capacity-aware inference drops tokens at the straggler~\cite{capacityaware}, UltraEP balances each micro-batch exactly on a
rack~\cite{ultraep}, and MoETuner places experts by an ILP~\cite{moetuner}; their thresholds and replica counts are empirical. The online-allocation analysis of~\cite{moeserving} bounds the
competitive ratio under drifting heat but gives no rebalancing period. Relief rebalances tokens among replicas every step and comes close to the per-step optimum on
Qwen3-30B-A3B~\cite{relief}. vExpert streams experts from host memory into HBM slots and states that a closed-form model of its gain is infeasible~\cite{vexpert}.
ISER-MoE replicates hot experts within a layer by NVLink-switch multicast and finds the layer time linear in the imbalance~\cite{iser}. These measure or optimize
balance; none predicts occupancy or the busiest rank from routing statistics, and our replication bounds concern static placement, not per-step rebalancing. We estimate the expected maximum from the routing distribution, bound the replication count, and separate which imbalance
each lever (placement, replication, per-batch rerouting) removes. The wrap-around bound is classical in preemptive scheduling~\cite{mcnaughton}; to our knowledge it has not been applied to
expert replication.

\paragraph*{Cost models that count tiles} ExpertPlex~\cite{expertplex} is the closest work to our step-time law. Its performance model takes as the MoE input
$x_{\mathrm{moe}}=\sum_{e:\,m_e>0}\lceil m_e/M_t\rceil$, the number of kernel tiles over the activated experts, with $M_t$ the tile height, and fits a
polynomial latency to it. This is our per-block form, and with a fixed tile height our padded form S is a combination of that count and occupancy. Counting
tiles is therefore not new here, and ExpertPlex validates it inside a full serving system, which we could not do at eight ranks. FastAFD sums the maximum of attention and FFN time over layers and reports a mean error of 2.9\% over 65 deployments~\cite{fastafd}, so taking a per-layer maximum
and summing is not new either. It charges each layer the full expert weights, which at small batches overcharges by the occupancy factor we predict.

What we add is on the routing side. ExpertPlex evaluates $x_{\mathrm{moe}}$ for a given layout; it has no maximum over ranks and no dependence on width.
We predict occupancy and the busiest rank from routing statistics as functions of $N$, bound the replication count, and test one calibration across two
widths, where our own transfer is unresolved. Expert-activation traces from production have been used to place experts across nodes and cut all-to-all
traffic~\cite{metatraces}, a cost that is a black box in our law. GEM reports that GPUs of one type differ in throughput by up to 27.7\% and that the
slowest one sets the layer time~\cite{gem}; our law has no per-device term, and in our measurements such variation is confounded with the node boundary.

\paragraph*{Disaggregating attention from experts} MegaScale-Infer~\cite{megascaleinfer}, Step-3~\cite{step3}, Expert-as-a-Service~\cite{eaas} and asynchronous serving~\cite{amoe} split attention and
FFN onto different GPUs; Step-3 argues that a 32-GPU decode unit beats EP320 under congestion and long context, in the direction of our node-boundary measurement. The attention:FFN ratio has a closed
form under a linear latency model~\cite{afdratio}, and node-level discreteness penalises it~\cite{afdbaidu}. Moebius switches between EP and TP at run time~\cite{moebius}. Our step-time law is the
EP-only counterpart.

\paragraph*{Elastic EP and communication} Recent systems keep EP running through rank failures by changing membership at run time and absorb the non-divisible width with redundant
experts~\cite{eep,elasticmoe}; we price that width directly. DeepEP~\cite{deepep}, UCCL-EP~\cite{ucclep} and NCCL~EP~\cite{ncclep} provide the dispatch/combine kernels, FAST schedules all-to-all traffic~\cite{fastnsdi}, and
rail-only networks bound the cost of forwarding it~\cite{railonly}. We use the allgather--reducescatter backend and do not fit $C_{\mathrm{comm}}$ (Section~\ref{sec:law}).
A one-sided all-to-all over NVLink has a fixed cost that dominates at small batches~\cite{nvlinkonesided}, and under dual-batch overlap only the exposed part of
dispatch adds to the step~\cite{ncclepoffload}; our law assumes no overlap. Changing the expert reduction order alone
changes generated text~\cite{detmoe}; placement experiments therefore compare step times, not outputs.

\section{Threats to validity}
\paragraph*{External} The engine results rest on one model and one corpus, the routing results on three models and three corpora (Sections~\ref{sec:p7e8} and~\ref{sec:p7e14}). The busiest-rank prediction needs
calibration from the served corpus (Table~\ref{tab:x1}). WikiText is not serving traffic; on the
code prompts of MBPP the prefill and window rules failed for all three models and the replication-margin rule for two. The share statistics belong to $E=32$, $64$ and $128$, so widths are comparable to other models at most
through $E/N$, which we have not tested. A rail cluster has no NVLink domain beyond four GPUs, and a supernode could change the node-boundary
result in either direction. Every width above four ranks here crosses a node boundary, and we have no eight-rank measurement inside one NVLink
domain; the single-node B300 run P7E13 is frozen but has not run. We could not try a second dispatch backend of the DeepEP kind: DeepEP, pplx and the other all-to-all kernels that vLLM supports are not
installed in our runtime, and its \texttt{naive} option is the same allgather--reducescatter exchange. vLLM's round-robin placement applies only to
models with expert groups and falls back to contiguous placement for Qwen3-30B-A3B, so it could not be an arm.

\paragraph*{Internal, routing side} Widths beyond 16 are computed from routes, not measured on an engine; routing does not depend on placement, but cost at those widths is unmeasured. Fluid arms ignore
finite-batch noise, and $R_{\min}$ is a greedy estimate. The window analysis draws from 128 documents, so $C=128$ overlaps its oracle. The CPU rules were not hash-frozen, and all but the first five were written after earlier analyses of the same routes. The Y2 bar was missed, and the
constant in the $\mathrm{CV}\,e(N)$ form is fitted to the data it describes.

\paragraph*{Internal, GPU side} The P7E1/E2 verdicts under amendment A1 are post hoc. Table~\ref{tab:e3} distinguishes the original P7E3 readings from its later guard on missing phase data. Within one allocation, a single server restart moved an $N=8$ step by up to \PsevenEtShiftTTpct\%, more than the 1.3\% we had seen across allocations, and P7E1/P7E2 compare arms across restarts. The four $N=8$ E3 batch sizes share the same A-to-C restart, leaving one default-linear contrast per batch. At $N=4$ two server starts differ by at most \PsevenGpuDriftFullMax\%, and linear drifts by up to \PsevenEtWithinFourMax\% within one server. The four $N=8$ server starts we have span \PsevenNfRangeEight--\PsevenNfRangeThirtyTwo\% by batch. The post hoc plan gives five paired starts per width 80\% power for a 1\% gain at two-sided 10\% if the between-start gain SD is at most \PsevenNfPairedFiveMax\%. That SD is unknown. The unpaired estimate at $B=32$ is \PsevenNfUnpairedThirtyTwo{} starts per arm. The eplb-N arm is a start-up option and cannot share a server with linear. The capture setting applies only to $N=8$. We did not time 32 ranks: that segment was cut for budget. The law's expert term is
modelled, not timed, because per-kernel tracing would have disturbed the timed segment, so ``the rest'' in Section~\ref{sec:gpu} is a difference and not a measured component. The law was tested at two widths. The planned prefill run (P7E9) would only report wave times, with no rule and no route record, so the prefill excess of Section~\ref{sec:routing} stays untested on the engine.

\section{Conclusion}
RouteSizer derives several constants of wide expert parallelism from routing statistics.
On recorded routes, routing statistics predict how loaded the busiest rank is within a few percent. That comes from a split-half check on one
corpus, and frozen checks of this load held on five further model--corpus pairs of two models and on all three corpora of a third. It needs calibration and served traffic
from the same corpus: across corpora the prediction stayed within the frozen band on \PsevenXoneH{} of \PsevenXoneN{} ordered pairs. The same
statistics predict the mean number of experts a rank touches within about one percent, and frozen checks of occupancy held on all five pairs
and on two of the third model's three corpora.
On the engine occupancy transfers, and imbalance does under contiguous placement but not after rebalancing. Routing statistics also bound replication from both sides, though the frozen margin on the
upper side failed on code prompts for two of the three models. They suggest that a statistics window is better counted in documents, although
tokens per document still help, and that a non-divisible width costs no extra
redundancy, which one of the five new pairs refuted narrowly. With arms in separate servers the one-node law underpredicted the two-node gain at larger batches. The observed restart shift was comparable to the gain at $B=32$ and much smaller at $B=128$. Doubling the measured single-unit $N=4$ decode rate projects higher throughput than the measured $N=8$ unit. Concurrent four-GPU units were not benchmarked. Width, the node boundary and capture settings changed together. Route statistics constrain replica choices. The rebalancing interval also needs a measure of heat drift, and width selection needs timings on the deployment topology. The next experiments time $N=8$ inside one node (P7E13, frozen, not run) and repeat $N=8$ across nodes with at least five server restarts, each running every arm, and a phase record long enough to time communication separately.

\section*{Acknowledgments}
Generative AI tools (Gemini Neon, Claude Opus and Claude Sonnet) were used to polish the language of the manuscript and to assist with experiment
design and verification. Claude also surveyed the literature and drafted the research plan, worked out the theoretical analysis, wrote the
experiment, scoring, analysis and figure-generation code, submitted the experiment runs and scored and analyzed their results, and drafted and
revised the manuscript text. The research idea is original to the authors. The authors checked the manuscript and its results and take responsibility for the accuracy and integrity of the work.

\bibliographystyle{IEEEtran}
\bibliography{refs/p7}

\end{document}